\documentclass[aps, pra, twocolumn, amsmath, amssymb, floatfix, superscriptaddress, nofootinbib, tighten, letterpaper, 10pt]{revtex4-2}

\usepackage{bm}
\usepackage{dcolumn}
\usepackage{physics}

\usepackage{xcolor}
\usepackage{graphicx}
\usepackage{subfigure}

\usepackage{comment}

\usepackage[colorlinks=true,
            linkcolor=blue,
            citecolor=blue,
            urlcolor=blue]{hyperref}

\renewcommand\vec[1]{\ensuremath\boldsymbol{#1}}

\begin{document}

\title{Bound states and non-Hermitian skin effects on ordinary lattice defects}

\author{Aiden J. Mains}
\affiliation{Department of Physics, Lehigh University, Bethlehem, Pennsylvania, 18015, USA}

\author{Jiaxin Zhong}
\affiliation{Key Laboratory of Modern Acoustics (Ministry of Education), Institute of Acoustics, Department of Physics, Nanjing University, Nanjing 210093, China}

\author{Yun Jing}
\affiliation{Graduate Program in Acoustics, The Pennsylvania State University, University Park, Pennsylvania, 16802, USA}

\author{Bitan Roy} 
\affiliation{Department of Physics, Lehigh University, Bethlehem, Pennsylvania, 18015, USA}

\begin{abstract}
Crystalline defects are ubiquitous in real materials. Yet their role in non-Hermitian (NH) systems remains largely unexplored. Here, combining theoretical analysis with acoustic lattice-based experiments, we showcase that ordinary lattice defects can host both topological bound states and NH skin effects. We investigate five common defect configurations, namely vacancies, Schottky pairs, substitutions, interstitials, and Frenkel pairs, and uncover a remarkable localization phenomenon: the entire spectrum can accumulate around a defect, even under periodic boundary conditions. Beyond the conventional directional (asymmetric) NH skin effect, we reveal an unconventional symmetric variant in which spectral weight accumulates around defects without a preferred spatial direction. Fascinatingly, such phenomena persist even when topological bound states are absent, highlighting the distinct origins of defect-bound states and NH skin accumulation. We experimentally validate these predictions using programmable NH acoustic lattices, demonstrating the characteristic spectral rearrangements and spatial localization patterns across all five defect configurations. Our findings establish ordinary lattice defects as versatile localization centers in NH systems and open avenues for exploring NH phenomena in experimentally accessible platforms.
\end{abstract}

\maketitle

\section{Introduction}

The interplay between band topology~\cite{Hasan2010TopologicalInsulators, Qi2011TopologicalInsulators, Chiu2016ClassificationTopologicalMatter} and non-Hermiticity gives rise to fascinating phenomena unique to non-Hermitian (NH) or open systems, among which biorthogonal bulk-boundary correspondence and NH skin effects are particularly prominent~\cite{Ghatak2019, FoaTorres2020, Bergholtz2021, Esaki2011, Liang2013, Yao2018a, Yao2018b, Gong2018, Kawabata2018, Shen2018, Kunst2018, Kawabata2019a, Zhou2019, Yokomizo2019, Kawabata2019b, Lee2019, Okuma2020, Zhang2020, Borgnia2020, Wu2020, Sun2021, Zhu2021, Schindler2021, Bhargava2021, Panigrahi2022, Manna2023, Chaturvedi2025, Salib2026, Das2024}. Although the latter are commonly associated with open boundary conditions, they can also emerge in systems with periodic boundary conditions that harbor topological lattice defects, such as disclinations~\cite{Sun2021} and dislocations~\cite{Schindler2021, Bhargava2021, Panigrahi2022}, or possess intrinsic inner boundaries, as in fractal lattices with their characteristic self-similar geometry~\cite{Manna2023}. Furthermore, dislocations in NH topological models can bind robust, isolated localized modes when the NH perturbations are sufficiently weak and the underlying Hermitian operator exhibits band inversion at a finite-momentum high-symmetry point in the Brillouin zone~\cite{Panigrahi2022}. Understanding the interplay between the topology of lattice defects and the emergence of localized bound states and NH skin effects around them has therefore become an important direction of research under the overarching theme of \emph{probes and responses of NH topological phases}. To establish the universal aspects of defect-bound modes and NH skin effects, in this work we demonstrate, both theoretically and experimentally, their manifestations in NH topological crystals hosting ordinary lattice defects (introduced shortly) that lack any topological character, such as a Frank angle or Burgers vector.

\begin{figure}
    \centering
    \includegraphics[width=1.00\linewidth]{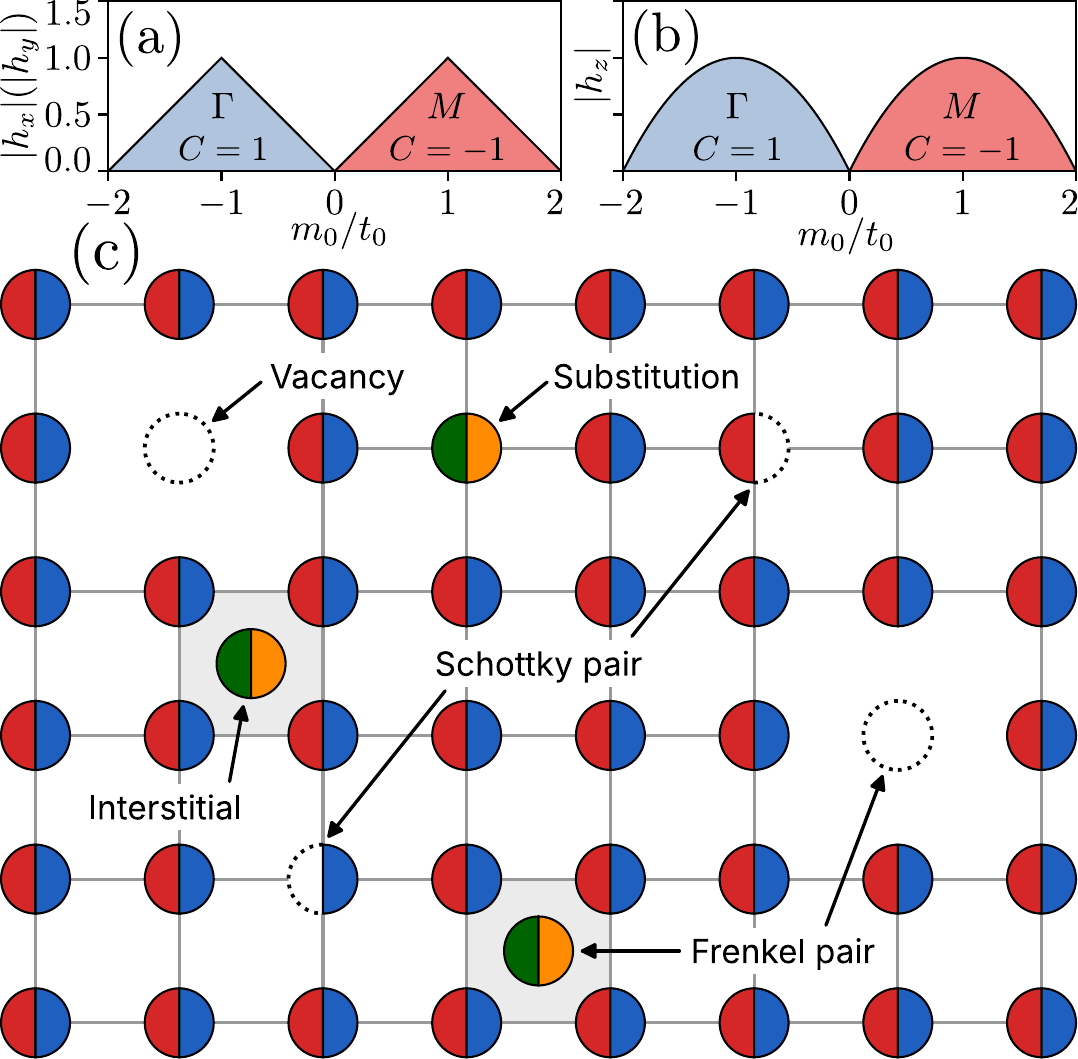}
    \caption{Phase diagram of the non-Hermitian (NH) Chern insulator model [Eq.~\eqref{eq:NHBlochQWZ}] in the presence of individual NH fields (a) $h_x$ or $h_y$ and (b) $h_z$, characterized by the first Chern number ($C$)~\cite{Kawabata2018, Panigrahi2022}. The $\Gamma$ and ${\rm M}$ phases are shown in blue and red shades, respectively, with $C=+1$ and $C=-1$, occupying the parameter regimes $-2<m_0/t_0<0$ and $0<m_0/t_0<2$, respectively. The white-shaded region is topologically trivial and contains exceptional points, where the Chern number is ill-defined. (c) A schematic illustration of five types of ordinary lattice defects in a \emph{diorbital} Qi-Wu-Zhang model. The two orbitals with opposite parity eigenvalues at each site are represented by red and blue half-circles. A vacancy is created by removing both orbitals from the same site. A Schottky defect is formed by eliminating complementary orbitals from two different sites of the square lattice, leaving behind the residual orbital (colored half-circles). A substitution defect is introduced by setting the NH field at a given site to a value corresponding to a topologically distinct parameter regime of the NH Qi-Wu-Zhang model [(a) and (b)] relative to the rest of the system, represented by a differently double-colored circle. An interstitial defect is realized by placing such a substitution site at an irregular position within the square lattice, leaving the rest of the lattice unaffected. A Frenkel pair can be viewed as a superposition of a vacancy and an interstitial. For a detailed discussion on these defects, consult Sec~\ref{sec:DefectsTheory}.
    }
    \label{fig:background}
\end{figure}

\begin{figure*}
    \centering
    \includegraphics[width=1.0\linewidth]{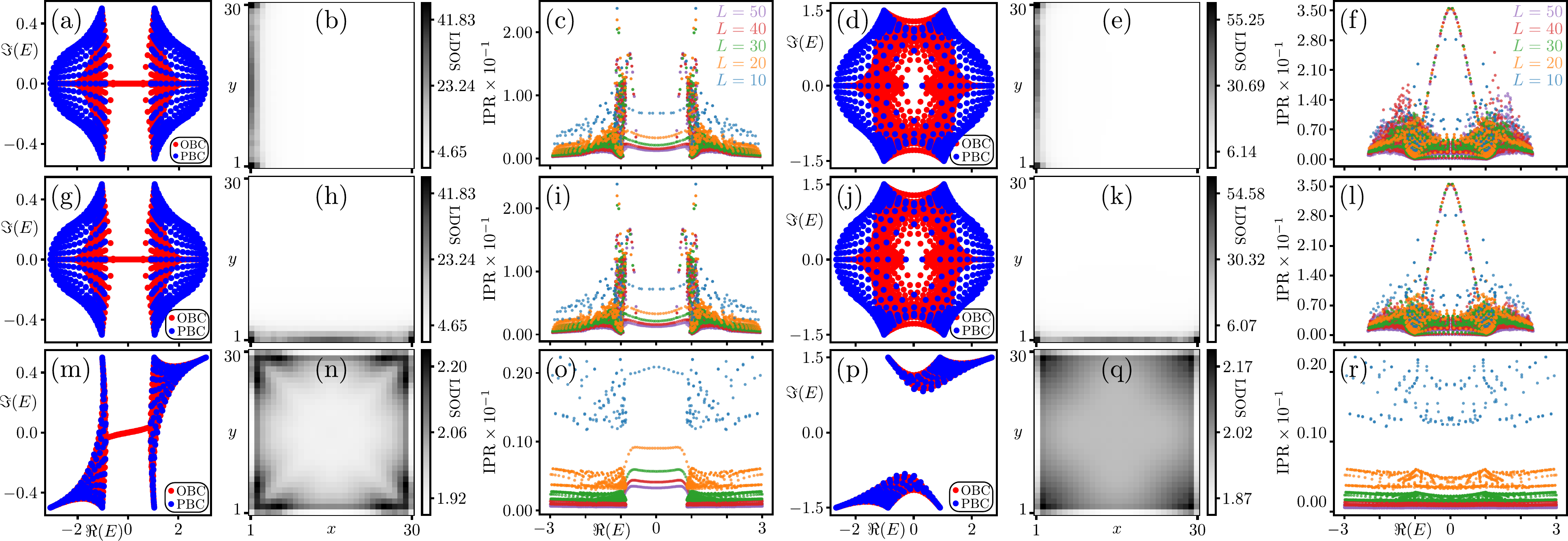}
    \caption{Energy spectrum and non-Hermitian (NH) skin effect on a square lattice described by the NH operator $H^{\rm NH}_{\rm QWZ}(\vec{k})$ [Eq.~\eqref{eq:NHBlochQWZ}]. Eigenvalue spectra of $H^{\rm NH}_{\rm QWZ}(\vec{k})$ on a square lattice for (a) $\vec h = 0.5 \; \hat x$, (d) $\vec h = 1.5 \; \hat x$, (g) $\vec h = 0.5 \; \hat y$, (j) $\vec h = 1.5 \; \hat y$, (m) $\vec h = 0.5 \; \hat z$, and (p) $\vec h = 1.5 \; \hat z$, with $m_0=t_0=t=1$, under open (red) and periodic (blue) boundary conditions, shown in the complex plane. The corresponding squared amplitudes of all left eigenvectors for systems with open boundary conditions are shown in (b), (e), (h), (k), (n), and (q), respectively. The corresponding inverse participation ratios (IPRs) of all left eigenstates for systems with open boundary conditions and varying system sizes $L=10,20,30,40,50$ are shown in (c), (f), (i), (l), (o), and (r), respectively, where $L$ denotes the linear dimension of the system along each direction, measured in units of $a$ (lattice spacing). For weak NH fields with magnitude $|{\vec h}|=0.5$, in-gap topological edge modes are clearly visible only under open boundary conditions, whereas these modes are absent for strong NH fields with magnitude $|{\vec h}|=1.5$. The IPRs in both topological and trivial regimes exhibit clear signatures of NH skin effects for NH fields $h_x$ and $h_y$, consistent with the accumulation of spectral weight of all left eigenmodes along one edge of the system. In this case, one of the reflection symmetries (hence the inversion symmetry) and the four-fold rotational symmetry are broken. This phenomenon is known as the conventional or asymmetric NH skin effect. By contrast, for the NH field $h_z$, the corresponding spatial profile preserves inversion symmetry, as well as the four-fold rotational symmetry. In this case, the IPR does not single out any mode with an anomalously large value. We refer to this phenomenon as the \emph{weak} symmetric NH skin effect, which is more prominently manifested in the spatial profiles of the corresponding left eigenmode amplitudes.
    }~\label{fig:squarelatticeNH}
\end{figure*}

Our analysis is based on the well-studied NH Qi-Wu-Zhang model for two-dimensional NH Chern or quantum anomalous Hall insulators~\cite{Qi2006, Bernevig2006}, guided by its phase diagram [Figs.~\ref{fig:background}(a) and~\ref{fig:background}(b)]~\cite{Kawabata2018, Panigrahi2022}, as well as the bulk-boundary correspondence and the nature of the NH skin effect~\cite{Salib2026}, illustrated in Fig.~\ref{fig:squarelatticeNH}. On such a model, we consider the role of ordinary lattice defects, which are ubiquitous in real materials and can profoundly influence their physical properties. Our joint theoretical and NH acoustic lattice-based (schematically shown in Fig.~\ref{fig:exp_setup}) experimental findings reveal that, in NH topological systems, such defects can serve as natural trapping centers for special states whose existence is rooted in the topology of the underlying material. Remarkably, they also give rise to unconventional patterns of wave accumulation, known as the NH skin effect, in the immediate vicinity of the defects. We demonstrate these phenomena for five representative types of lattice defects: vacancies, Schottky pairs, substitutions, interstitials, and Frenkel pairs, devoid of any topological character. See Fig.~\ref{fig:background}(c).

\subsection{Summary of main results}

Given the close agreement between the theoretical predictions and experimental findings, we provide a more detailed summary of the theoretical results, followed by brief comments on the experimental findings with references to the relevant figures. We first consider a vacancy, created by removing an atom from its regular position in the lattice. We find that isolated states emerge within the energy gap and become localized around the vacancy when the NH field is sufficiently weak. These states disappear upon increasing the NH field strength, demonstrating their topological origin. Interestingly, the collective behavior of all the left (or right) states reveals a distinct pattern: their amplitudes accumulate preferentially on one side of the vacancy, while the defect-bound states themselves exhibit a different spatial bias for lattice symmetry breaking NH fields. This directional accumulation is a hallmark of the asymmetric NH skin effect. When the NH field is oriented differently, such that it preserves specific lattice symmetries, the accumulation becomes symmetric around the vacancy, revealing a distinct form of the NH skin effect. These findings are illustrated in Figs.~\ref{fig:vacancy_ipr_x} and~\ref{fig:vacancy_ipr_z}.

We next extend our investigation to a Schottky pair, consisting of vacancy defects for two complementary orbitals at separate lattice sites. Thus each such site can be considered as \emph{half-vacancy}. Despite their spatial separation, these two defect cores jointly support localized states whose existence again depends on the underlying topological phase. The NH skin effect develops around both defect cores, exhibiting either directional or symmetric accumulation depending on the orientation of the NH field. Thus, even a pair of spatially separated partial defects can act collectively as a center for both topological mode localization and NH skin accumulation, as demonstrated in Figs.~\ref{fig:schottky_ipr_x} and~\ref{fig:schottky_ipr_z}.

We further investigate substitution defects, in which an atom is replaced by another without removing any lattice sites. Here, changing the local properties of a single lattice cell relative to its surroundings, namely the on-site NH field, produces isolated, defect-bound states. Their disappearance upon reversing the background (substitution localized) NH field from topological (trivial) to trivial (topological) parameter regime confirms the topological character of defect-bound modes. The associated NH skin effect again displays either asymmetric or symmetric spatial accumulation, depending on the discrete lattice symmetries of the NH fields, as shown in Figs.~\ref{fig:substitution_ipr_x} and~\ref{fig:substitution_ipr_z}.

An interstitial defect, introduced by placing an additional atom between the regular lattice sites, provides another route to realizing these phenomena, qualitatively similar to the ones observed with a substitution defect. We find that the added site can host robust localized states, while the collective wave amplitudes exhibit the characteristic asymmetric or symmetric NH skin effect, depending on the NH field orientation. These findings, presented in Figs.~\ref{fig:interstitial_ipr_x} and~\ref{fig:interstitial_ipr_z}, establish that the proposed phenomena of defect-bound topological modes and NH skin effects therein do not require the removal or modification of an existing lattice site.

Finally, we examine a Frenkel pair, which combines a vacancy with an interstitial defect and naturally occurs when an atom leaves its regular position and occupies an interstitial location. The resulting localized states predominantly reside around the vacancy component of the defect, while the collective wave accumulation can be distributed differently between the two defect cores. The corresponding NH skin effect retains its asymmetric or symmetric character, depending on the NH field orientation, as illustrated in Figs.~\ref{fig:frenkel_pair_ipr_x} and~\ref{fig:frenkel_pair_ipr_z}.

\begin{figure*}[t!]
    \centering
    \includegraphics[width=\linewidth]{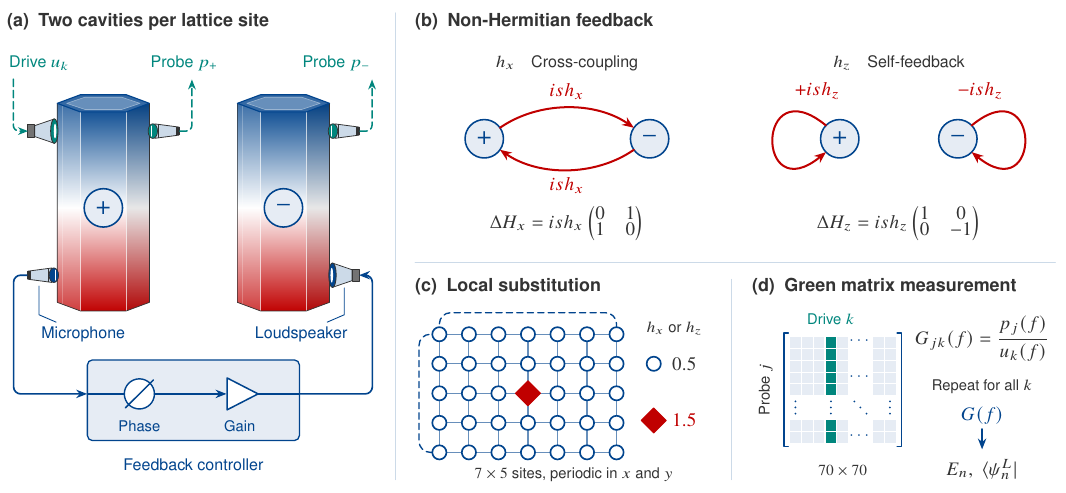}
    \caption{Experimental realization of ordinary lattice defects in a non-Hermitian (NH) acoustic lattice. (a) Two acoustic cavities representing the orbitals of opposite parities ($+$ and $-$) at a given lattice site. The color gradients illustrate the dipolar pressure profiles. The solid line shows one of the two feedback paths connecting the cavities, while the dashed arrows indicate the external drive and the pressure measurements. (b) Feedback paths implementing the NH fields $h_x$ (left) and $h_z$ (right). The red arrows denote the field-dependent contributions to the acoustic Hamiltonian. (c) A single substitution in a $5 \times 7$ lattice. The NH field strength is $0.5$ at the regular sites (open circles) and $1.5$ at the substituted site (red diamond). The dashed lines show a few representative links imposing periodic boundary conditions in both directions. (d) Schematic representation of the Green's matrix $G(f)$. Exciting orbital $k$ and measuring the complex pressure at all orbitals yields the highlighted column. The lattice in (c) has $70$ orbitals, yielding a $70\times70$ Green's matrix.}
    \label{fig:exp_setup}
\end{figure*}

To establish the experimental relevance of these theoretical findings, we implement the five types of defects in programmable NH acoustic lattices~\cite{Zhang2021AcousticNHSE, Cheng2023RevealingTopology, Chen2024RobustTemporalAdiabatic, Zhong2025HigherOrderSkinEffect, Zhong2025SpectralTransition, Zhang2026HiddenMultistability, Liu2026HigherDimensionalPointGap, Wu2026DislocationNHSE, Yuan2026ErraticNHSE, Mains2026OrdinaryDefectsTopology, Zhong2026DislocationBoundStates, Zhong2026NonBlochSupercells, Zhong2026ErraticNHLocalization, Zhao2026NonBlochExceptionalPoints} with periodic boundary conditions in both directions. 
As schematically illustrated in Fig.~\ref{fig:exp_setup}, two acoustic cavities at each lattice site represent the two orbitals of opposite parities, while programmable feedback allows us to independently control the on-site frequencies and hopping amplitudes. By exciting each cavity in turn and measuring the complex pressure responses in all cavities, we construct the frequency-dependent Green's matrix, from which we extract the complex eigenfrequencies and spatial profiles of the left eigenmodes. Specifically, the results for vacancy and Schottky pair defects are presented in Figs.~\ref{fig:exp_vacancy} and~\ref{fig:exp_schottky}, respectively. The corresponding observations for substitution and interstitial defects are shown in Figs.~\ref{fig:exp_substitution} and~\ref{fig:exp_interstitial}. The Frenkel pair results are displayed in Fig.~\ref{fig:exp_frenkel}.

\subsection{Organization}

The remainder of this paper is organized as follows. In the next section (Sec.~\ref{sec:background}), we introduce the lattice-based model for NH topological phases, discuss its phase diagram, and the resulting NH skin effect in defect-free lattices. Theoretical findings of localized modes bound to five types of ordinary lattice defects and the NH skin skin effect around them are discussed in Sec.~\ref{sec:DefectsTheory}. Section~\ref{sec:acoustic} is devoted to unfolding the experimental observations of such phenomena on NH acoustic lattices. Summary and generalizations of our findings, and possible future directions are discussed in Sec.~\ref{sec:finalsummary}.

\section{Background}~\label{sec:background}

Our forthcoming discussion of topological bound states localized around ordinary lattice defects and the resulting NH skin effects therein, which can emerge even under periodic boundary conditions, would largely benefit from an introductory overview of the lattice model, its phase diagram, and the symmetry relation of the NH skin effects arising in the defect-free lattice only under open boundary conditions. This overview will also help to introduce and contrast the conventional or asymmetric NH skin effects with the unusual or symmetric NH skin effects. We address these topics in the following two subsections.

\begin{figure*}
    \centering
    \includegraphics[width=1.0\linewidth]{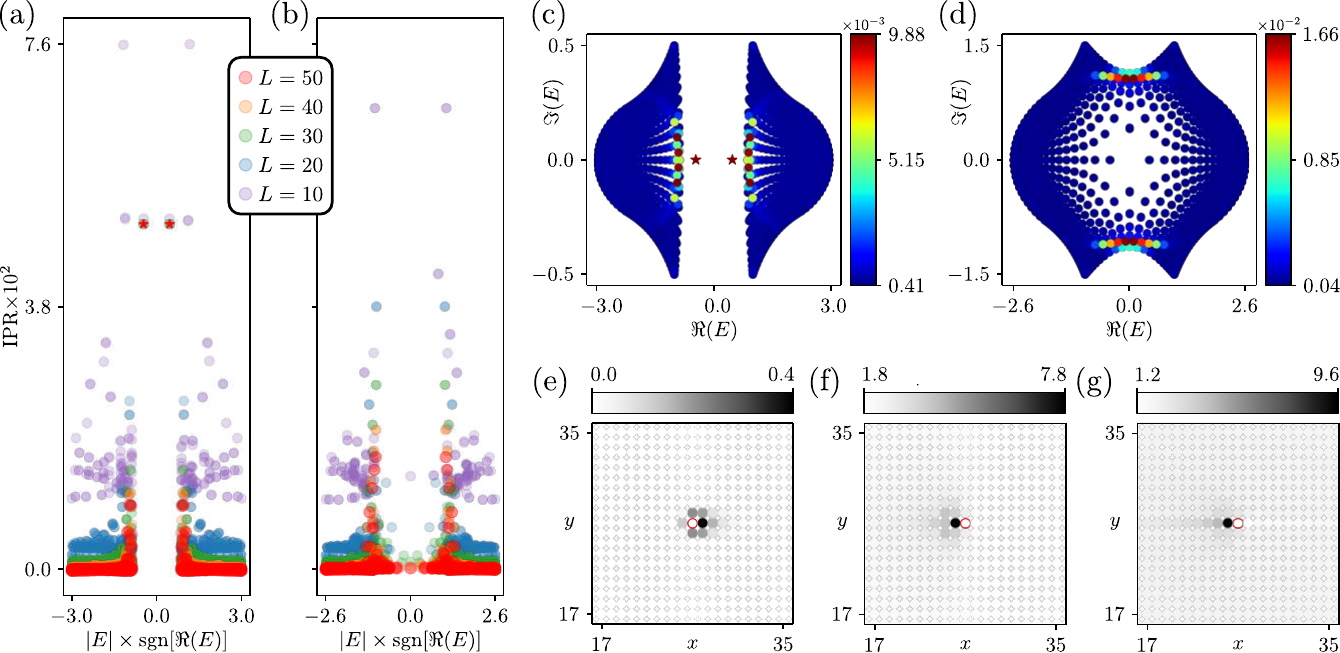}
    \caption{Inverse participation ratio (IPR), eigen spectrum (color-coded according to the IPR value), and local density of states for a square lattice with a single vacancy defect at the center (red circle). We take $m_0=-1.0$ so that the topologically nontrivial system is in the ${\rm M}$ phase, and set $t=t_0=1$. The non-Hermitian parameter $h_{x}=0.5$ [(a), (c), (e), and (f)] and $h_{x}=1.5$ [(b), (d), and (g)], respectively placing the system in topological and trivial regimes. The IPR of the left-eigenvectors for increasing system size $L=10a,20a,30a,40a,50a$ [(a) and (b)], where $a$ is the lattice spacing. In (a), the two highest-IPR states in the $L=50a$ lattice are identified with the `$\star$' symbol. Panels (c) and (d) show the complex eigen-spectrum of the $L=50a$ system, where eigenvalues are colored according to their IPR values, and in (c) the same two highest-IPR from (a) are marked with the `$\star$' symbol. (e) The joint local density of states for two eigenstates marked by the `$\star$' symbol, showing its \emph{asymmetric} distribution around the vacancy site. (f) and (g) show the local density of states of all left-eigenvectors, showing the \emph{asymmetric} non-Hermitian skin effect located near the defect site, for $h_{x}=0.5$ and $h_{x}=1.5$, respectively. We arrive at qualitatively similar results for IPR and local density of states for the right eigenvectors. Throughout we impose periodic boundary conditions in both directions.
    }~\label{fig:vacancy_ipr_x}
\end{figure*}

\subsection{Model and phase diagram}

We consider a Chern insulator on a square lattice described by the Qi-Wu-Zhang (QWZ) model with the Hamiltonian explicitly given by~\cite{Qi2006, Bernevig2006} 
\begin{equation}
H_{\rm QWZ}(\vec k)=\vec \tau \cdot \vec d (\vec k) \equiv \tau_x d_x(\vec{k}) + \tau_y d_y(\vec{k}) + \tau_z d_z(\vec{k}), 
\end{equation}
where $\vec \tau$ denotes the vector of Pauli matrix acting on the orbital degrees of freedom, and
\begin{equation}~\label{eq:dvector}
    \vec{d}(\vec{k})= 
    \begin{pmatrix}
        t \sin (k_x a) \\ t \sin (k_y a) \\ m_0 + t_0 \cos( k_x a) + t_0 \cos (k_y a)
    \end{pmatrix}.
\end{equation}
Here $a$ is the lattice spacing, $t$ and $t_0$ denote the hopping amplitudes between orbitals with opposite and same parity on nearest-neighbor sites, respectively, and $\vec{k}$ is the crystal momentum. The on-site staggered potential $m_0$, which distinguishes the two orbitals with opposite parity eigenvalues ($\pm$), determines the topological character of $H_{\rm QWZ}(\vec k)$ through the first Chern number ($C$) of the valence band, for example, defined as~\cite{Thouless1982, Haldane1988}
\begin{equation}~\label{eq:ChernNumber}
    C= \int_{\rm FBZ} \frac{d^2\vec k}{4 \pi}  \big[\partial_{k_x} \hat{\vec d} (\vec k) \times \partial_{k_y} \hat{\vec d}(\vec k)\big] \cdot \hat{\vec d} (\vec k)
\end{equation}
where $\hat {\vec d} (\vec k) = \vec d (\vec k) / | \vec d ( \vec k)|$ and the integral extends over the first Brillouin zone (FBZ).

With the chosen form of the $\vec{d}$-vector [Eq.~\eqref{eq:dvector}], the Qi-Wu-Zhang model supports topological and trivial insulating phases for $|m_0/t_0|<2$ and $|m_0/t_0|>2$, respectively. The topological regime comprises two distinct phases: $-2<m_0/t_0<0$ and $0<m_0/t_0<2$, characterized by Chern numbers $C=+1$ and $C=-1$, with band inversions occurring at the $\Gamma=(0,0)$ and ${\rm M}=(1,1)\pi/a$ points in the first Brillouin zone, respectively. Accordingly, these phases are known as the $\Gamma$ and ${\rm M}$ phases, respectively. Both phases support topologically robust one-dimensional chiral edge modes; however, only the latter hosts a zero-energy localized mode near the core of a dislocation defect, which locally breaks the translational symmetry of the underlying crystal. The ${\rm M}$ phase is therefore also known as the translationally active topological phase~\cite{Ran2009, Teo2010, Juricic2012, Nag2021, Roy2021}.

\begin{figure*}
    \centering
    \includegraphics[width=1.\linewidth]{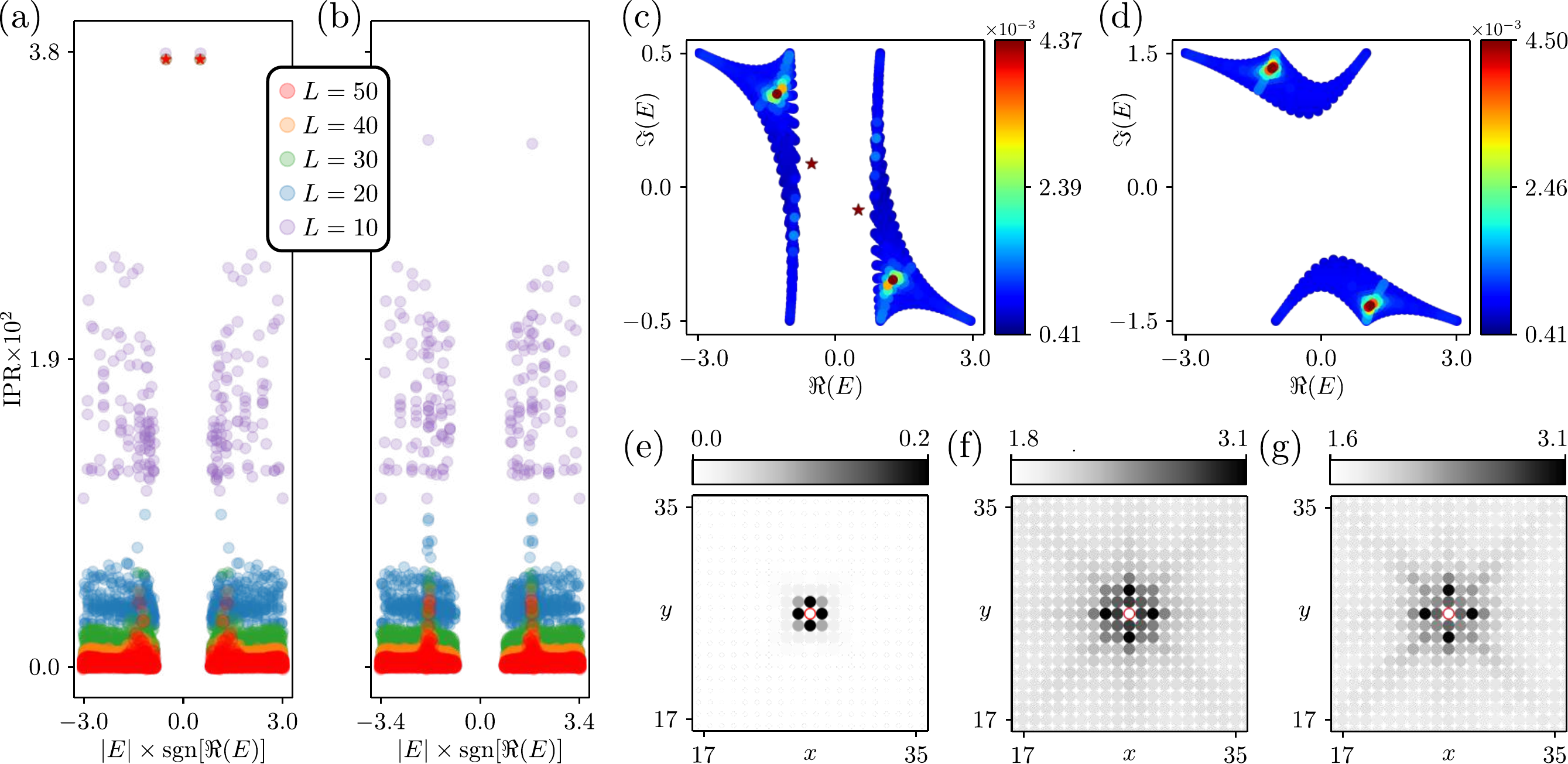}
    \caption{Inverse participation ratio (IPR), eigen spectrum (color-coded according to the IPR value), and local density of states for a square lattice with a single vacancy defect at the center (red circle). We take $m_0=-1.0$ so that the topologically nontrivial system is in the ${\rm M}$ phase, and set $t=t_0=1$. The non-Hermitian parameter $h_{z}=0.5$ [(a), (c), (e), and (f)] and $h_{z}=1.5$ [(b), (d), and (g)], respectively placing the system in topological and trivial regimes. The IPR of the left-eigenvectors for increasing system size $L=10a,20a,30a,40a,50a$ [(a) and (b)], where $a$ is the lattice spacing. In (a), the two highest-IPR states in the $L=50a$ lattice are identified with the `$\star$' symbol. Panels (c) and (d) show the complex eigen-spectrum of the $L=50a$ system, where eigenvalues are colored according to their IPR values, and in (c) the same two highest-IPR from (a) are marked with the `$\star$' symbol. (e) The joint local density of states for two eigenstates marked by the `$\star$' symbol, showing its symmetric distribution around the vacancy. (f) and (g) show the local density of states of all left-eigenvectors, showing the \emph{symmetric} non-Hermitian skin effect located near the defect site, for $h_{z}=0.5$ and $h_{z}=1.5$, respectively. We arrive at qualitatively similar results for IPR and local density of states for the right eigenvectors. Throughout we impose periodic boundary conditions in both directions.
    }~\label{fig:vacancy_ipr_z}
\end{figure*}

Although the topology of a Chern or quantum anomalous Hall insulator does not rely on any crystallographic symmetry, the square-lattice Qi-Wu-Zhang model possesses several lattice symmetries that are worth discussing to understand the NH skin effect, addressed later in this section. With the chosen form of the $\vec{d}$-vector [Eq.~\eqref{eq:dvector}], the Qi-Wu-Zhang model is invariant under (a) reflection about the $x$ axis, generated by $R_x=\tau_z {\mathcal K}$, where ${\mathcal K}$ denotes complex conjugation; (b) reflection about the $y$ axis, generated by $R_y=\tau_0 {\mathcal K}$, where $\tau_0$ is the two-dimensional identity matrix; and (c) four-fold ($C_4$) rotation about the $z$ axis, generated by $R^{z}_{\pi/2}= \exp \left( - \tau_z \pi /4\right)$, under which $\vec{k}=(k_x,k_y) \to (k_y,-k_x)$. As the inversion on a square lattice is the product of reflections about $x$ and $y$ axes, the Qi-Wu-Zhang model preserves (d) the inversion symmetry, generated by $\Pi=\tau_3$.

In this work, we break the Hermiticity of the Qi-Wu-Zhang model by coupling it to a three-component NH field ($\vec{h}$), explicitly given by
\begin{equation}~\label{eq:NHfields}
H_{\rm NH}= {\vec \tau} \cdot(i \; \vec h) \equiv i \left( \tau_x h_x + \tau_y h_y + \tau_z h_z \right),
\end{equation}
where $i^2=-1$ and $\vec h = (h_x,h_y,h_z)\in \mathbb{R}^3$ is a real-valued vector. The resulting total NH operator reads
\allowdisplaybreaks[4]
\begin{equation}~\label{eq:NHBlochQWZ}
\mathcal{H}^{\rm NH}_{\rm QWZ}(\vec k)=H_{\rm QWZ} (\vec{k}) + H_{\rm NH}=\vec \tau \cdot (\vec d (\vec k) + i \vec h)
\equiv {\vec \tau} \cdot {\vec d}_{\rm NH}(\vec k).
\end{equation}
It has been shown that the phase diagram of the NH Qi-Wu-Zhang model $\mathcal{H}^{\rm NH}_{\rm QWZ}(\vec k)$ can likewise be obtained from the first Chern number by replacing $\vec d(\vec k)$ with $\vec d_{\rm NH}(\vec k)=\vec d (\vec k) + i \; \vec h$ in Eq.~\eqref{eq:ChernNumber} and subsequently taking the \emph{real} part of $C$~\cite{Panigrahi2022, Zhong2026DislocationBoundStates}. The resulting phase diagrams in the $(m_0, h_x)$ or $(m_0, h_y)$ and $(m_0, h_z)$ planes are shown in Figs.~\ref{fig:background}(a) and~\ref{fig:background}(b), respectively.

\begin{figure*}
    \centering
    \includegraphics[width=1.\linewidth]{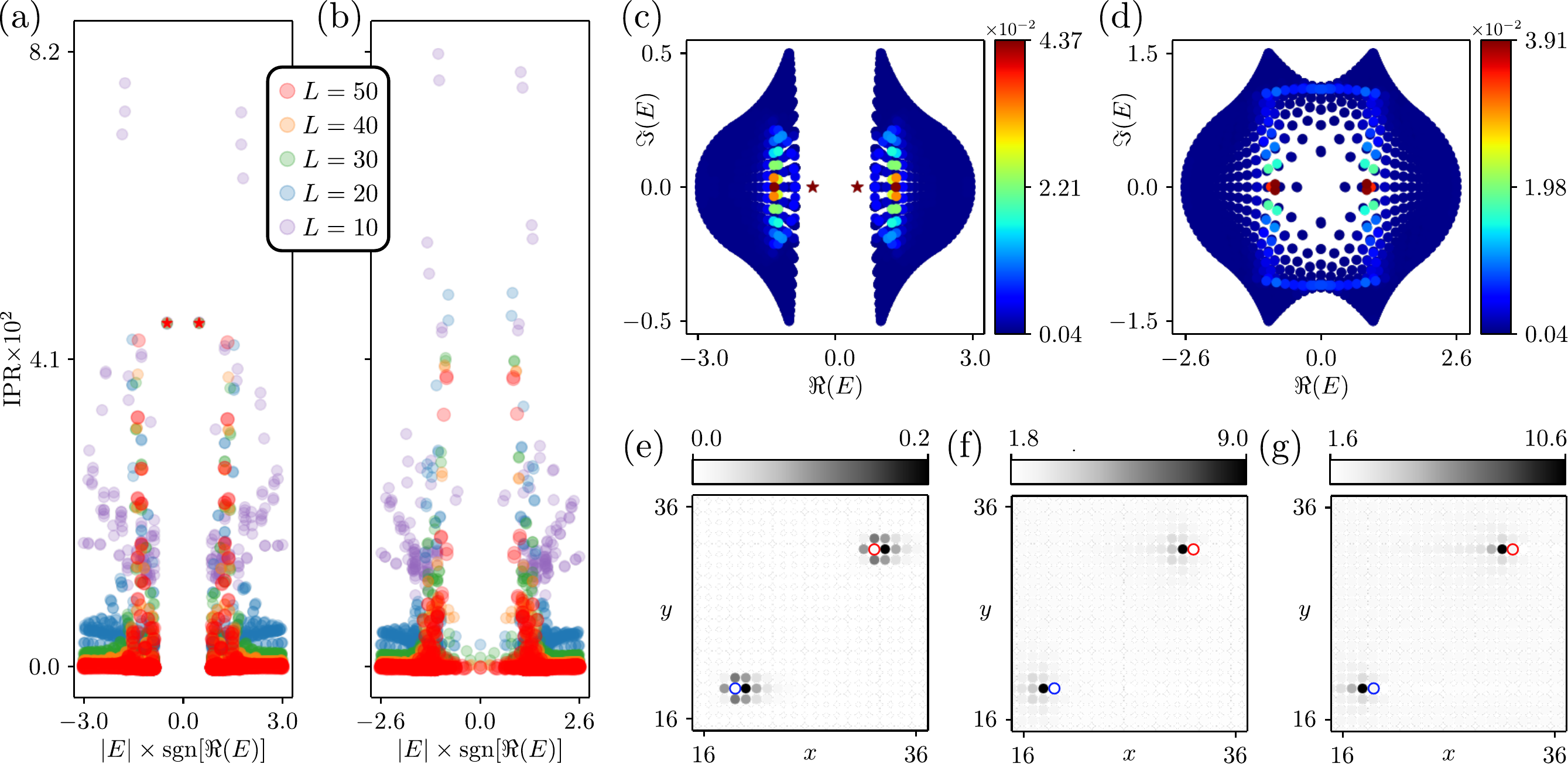}
    \caption{Inverse participation ratio (IPR), eigen spectrum (color-coded according to the IPR value), and local density of states for a square lattice with a single Schottky pair defect (red and blue circles). We take $m_0=-1.0$ so that the topologically nontrivial system is in the ${\rm M}$ phase, and set $t=t_0=1$. The non-Hermitian parameter $h_{x}=0.5$ [(a), (c), (e), and (f)] and $h_{x}=1.5$ [(b), (d), and (g)], respectively placing the system in topological and trivial regimes. The IPR of the left-eigenvectors for increasing system size $L=10a, 20a, 30a, 40a, 50a$ [(a) and (b)], where the separation of the defect pair increases with $L$ and takes values $3\sqrt2a, 5\sqrt2a, 7\sqrt2a, 11\sqrt2a, 13\sqrt2a$, respectively, and $a$ is the lattice spacing. In (a), the two highest-IPR states in the $L=50a$ lattice are identified with the `$\star$' symbol. Panels (c) and (d) show the complex eigen-spectrum of the $L=50a$ system, where eigenvalues are colored according to their IPR values, and in (c) the same two highest-IPR from (a) are marked with the `$\star$' symbol. (e) The joint local density of states for two eigenstates marked by the `$\star$' symbol, showing its \emph{asymmetric} distribution around each half-vacancy sites (defect cores) associated the Schottky pair defect. (f) and (g) show the local density of states of all left-eigenvectors, showing the \emph{asymmetric} non-Hermitian skin effect located near the defect sites, for $h_{x}=0.5$ and $h_{x}=1.5$, respectively. We arrive at qualitatively similar results for IPR and local density of states for the right eigenvectors. Throughout we impose periodic boundary conditions in both directions.
    }~\label{fig:schottky_ipr_x}
\end{figure*}

In the absence of translational symmetry, as in lattices with open boundary conditions or crystal defects (topological or ordinary), the Chern number is no longer well defined because the notion of a Brillouin zone then becomes moot. Nevertheless, its nontrivial quantized value leaves signatures in the form of topologically robust gapless modes, such as edge and defect states. Once translational symmetry is broken, the NH Bloch operator must also be expressed in its corresponding real-space tight-binding representation, which for the NH Qi-Wu-Zhang model [Eq.~\eqref{eq:NHBlochQWZ}] on a square lattice reads as
\allowdisplaybreaks[4]
\begin{eqnarray}~\label{eq:realspaceTB}
{\mathcal H}_{\rm TB} &=& \sum_{\vec{r}} \bigg[ \bigg(
\sum_{j=x,y} \bigg\{ \frac{t}{2i} \Psi^{\dagger}_{\vec{r}} \tau_j \Psi_{\vec{r}+\hat{e}_j} 
+ \frac{t_0}{2} \Psi^{\dagger}_{\vec{r}} \tau_3 \Psi_{\vec{r}+\hat{e}_j} \bigg\} \nonumber \\
&+& {\rm H.c.} \bigg) + \Psi^{\dagger}_{\vec{r}} (m_0 \tau_z + i \vec \tau \cdot \vec h) \Psi_{\vec{r}} \bigg] + \cdots
\end{eqnarray}
where $\vec r =(x,y)$ denotes the position vector, and the two-component spinor is defined as $\Psi^\top_{\vec r}=(c_{\vec r,+},c_{\vec r,-})$ with $c_{\vec r,\tau}$ denoting the fermionic annihilation operator at $\vec r$ with parity $\tau=\pm$, and $\top$ denoting transposition. Here, $\hat e_j=a\hat j$, where $\hat j$ is the unit vector along the $j=x,y$ direction. For brevity, we omit the additional hopping terms required to implement periodic boundary conditions, which are indicated by the ellipses in Eq.~\eqref{eq:realspaceTB}.

However, note that the above tight-binding description [Eq.~\eqref{eq:realspaceTB}] allows hopping only along the two principal axes ($x$ and $y$) and between nearest-neighbor sites separated by a distance $a$ (the lattice spacing). In amorphous lattices, however, sites occupy irregular positions (not considered here), while interstitial and Frenkel pair defects introduce sites that are neither aligned with these principal axes relative to their neighbors nor separated from them by a distance $a$. To accommodate such configurations, we generalize ${\mathcal H}_{\rm TB}$ [Eq.~\eqref{eq:realspaceTB}] using symmetry considerations. Specifically, we replace each term in the $\vec d$-vector with its real-space symmetry-analogous counterpart, ensuring that they transform identically under four-fold rotations about the $z$ axis and reflections about the $x$ and $y$ axes~\cite{Agarwala2017, Agarwala2020, Manna2022, Salib2024}. These operations exhaust the discrete spatial symmetries of the square lattice. The resulting generalized NH tight-binding operator reads as
\allowdisplaybreaks[4]
\begin{eqnarray}~\label{eq:angleTB}
\mathcal H_{\rm gen} &=& \sum_{j \neq k} \exp\left[ 1-\frac{r_{jk}}{r_0}\right] \; \frac{\Theta(R - r_{jk})}{2} c^\dagger_j  \nonumber \\
&\times& \bigg[ \frac{t}{i} \bigg( \tau_x \cos \phi_{jk}   
+ \tau_y \sin \phi_{jk} \bigg)+ t_0 \tau_3 \bigg] c_k \nonumber \\
&+& \sum_j c_j^\dagger (m_0 \tau_z +i {\vec \tau} \cdot \vec h) c_j 
+ \cdots 
\end{eqnarray}
where $r_{jk}=|\vec{r}_j-\vec{r}_k|$ and $\phi_{jk}$ denote the distance and azimuthal angle between the $j$th and $k$th sites, located at $\vec{r}_j$ and $\vec{r}_k$, respectively; $c^\top_j=\left( c_{+,j}, c_{-,j} \right)$ is a two-component spinor, with $c_{\tau,j}$ denoting the fermionic annihilation operator of parity $\tau=\pm$ on the $j$th site; and $\Theta$ is the Heaviside step function. Notice that, for $1 < R/a < \sqrt{2}$ and $r_0=a$, the generalized tight-binding operator reduces to ${\mathcal H}_{\rm TB}$ in Eq.~\eqref{eq:realspaceTB}, while also accommodating arbitrary lattice defects, which we discuss in detail in Sec.~\ref{sec:DefectsTheory}. Next, we discuss the bulk-boundary correspondence and NH skin effect in this model on a regular, defect-free square lattice.

\begin{figure*}
    \centering
    \includegraphics[width=1.\linewidth]{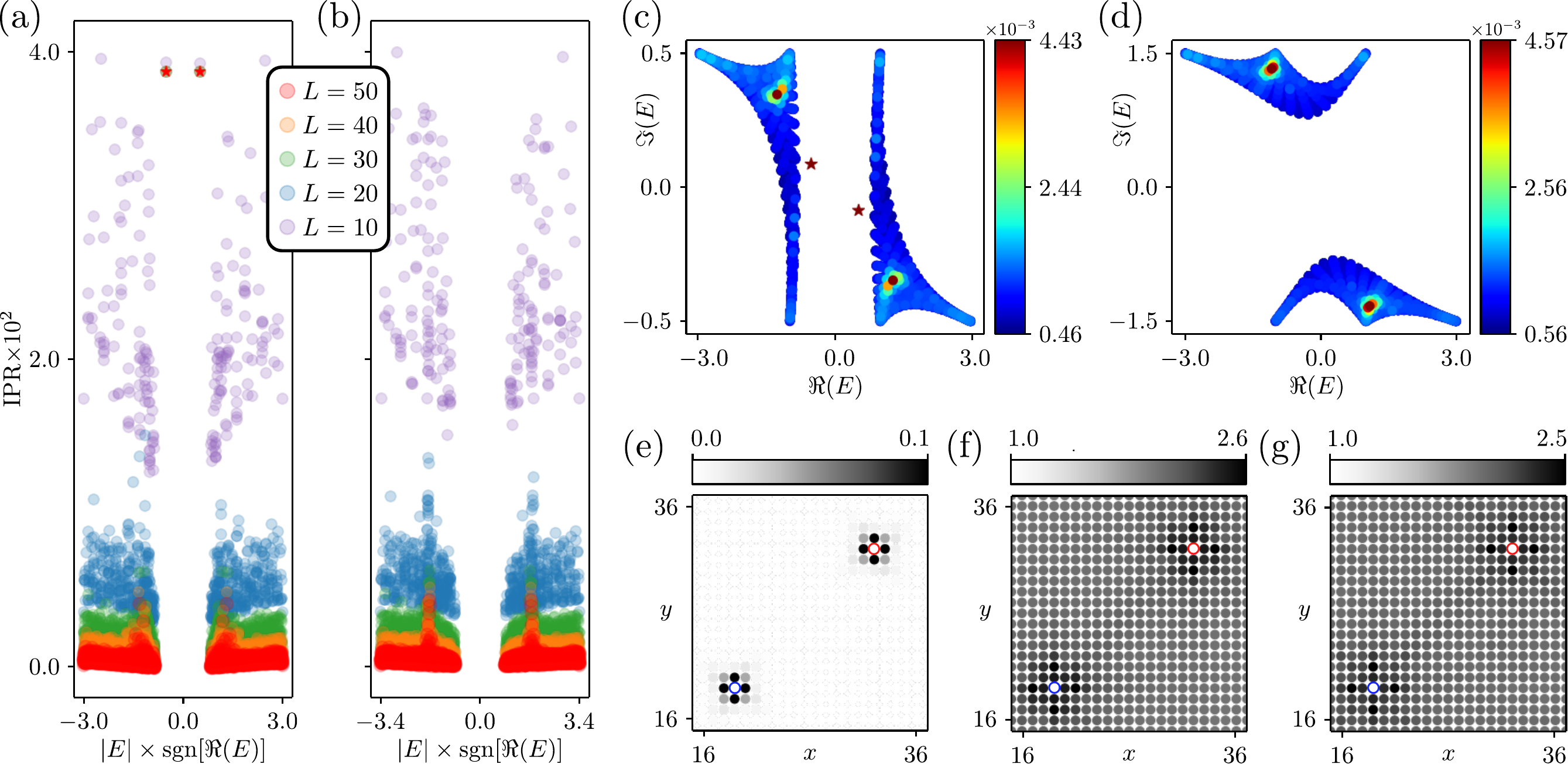}
    \caption{Inverse participation ratio (IPR), eigen spectrum (color-coded according to the IPR value), and local density of states for a square lattice with a single Schottky pair defect (red and blue circles). We take $m_0=-1.0$ so that the topologically nontrivial system is in the ${\rm M}$ phase, and set $t=t_0=1$. The non-Hermitian parameter $h_{z}=0.5$ [(a), (c), (e), and (f)] and $h_{z}=1.5$ [(b), (d), and (g)], respectively placing the system in topological and trivial regimes. The IPR of the left-eigenvectors for increasing system size $L=10a, 20a, 30a, 40a, 50a$ [(a) and (b)], where the separation of the defect pair increases with $L$ and takes values $3\sqrt2a, 5\sqrt2a, 7\sqrt2a, 11\sqrt2a, 13\sqrt2a$, respectively, and $a$ is the lattice spacing. In (a), the two highest-IPR states in the $L=50a$ lattice are identified with the `$\star$' symbol. Panels (c) and (d) show the complex eigen-spectrum of the $L=50a$ system, where eigenvalues are colored according to their IPR values, and in (c) the same two highest-IPR from (a) are marked with the `$\star$' symbol. (e) The joint local density of states for two eigenstates marked by the `$\star$' symbol, showing its \emph{symmetric} distribution around each half-vacancy sites (defect cores) associated the Schottky pair defect. (f) and (g) show the local density of states of all left-eigenvectors, showing the \emph{symmetric} non-Hermitian skin effect located near the defect sites, for $h_{z}=0.5$ and $h_{z}=1.5$, respectively. We arrive at qualitatively similar results for IPR and local density of states for the right eigenvectors. Throughout we impose periodic boundary conditions in both directions.
    }~\label{fig:schottky_ipr_z}
\end{figure*}

\subsection{Non-Hermitian skin effects in a regular lattice}~\label{subsec:NHskinregularlattice}

Since the phase diagrams of the NH Qi-Wu-Zhang model are well established in the literature [see Figs.~\ref{fig:background}(a) and~\ref{fig:background}(b)]~\cite{Kawabata2018, Panigrahi2022}, we focus here on its spectral properties, particularly the bulk-boundary correspondence and NH skin effects for different orientations of the NH field ($\vec{h}$). The results are presented in Fig.~\ref{fig:squarelatticeNH} and discussed below, providing the foundation for our analysis of ordinary lattice defects with this model.

As can be seen from the eigenspectrum of $\mathcal H_{\rm gen}$ [Eq.~\eqref{eq:angleTB}], a defect-free square lattice with open boundary conditions supports in-gap modes only within the topological parameter regime of the original Qi-Wu-Zhang model and for weak $\vec{h}$. These modes correspond to edge states and are absent in the trivial regime, realized for sufficiently strong $\vec{h}$, even within the topological parameter regime for the Hermitian Qi-Wu-Zhang model. The results are obtained for a fixed set of parameters, $m_0=t=t_0=1$. However, this behavior persists throughout the entire topological range of the original Qi-Wu-Zhang model, namely, $|m_0/t_0|<2$. By contrast, for $|m_0/t_0|>2$, no edge modes are found for any value of $\vec{h}$, and the system always remains topologically trivial.

While the existence of edge modes reflects the underlying topology, the NH skin effect is a more universal feature of the NH Qi-Wu-Zhang model, being entirely insensitive to the topology of the system and occurring for any finite $|\vec{h}|$ and arbitrary $m_0/t_0$. We analyze the NH skin effect and its connection to the crystallographic symmetries of the original (Hermitian) Qi-Wu-Zhang model, discussed in the preceding subsection, for three distinct orientations of the NH field, namely $h_x$, $h_y$, and $h_z$~\cite{Salib2026}.

The NH term $i\tau_x h_x$ [see Eq.~\eqref{eq:NHfields}] breaks reflection symmetry about the $y$ axis and fourfold rotational symmetry about the $z$ axis, while preserving reflection symmetry about the $x$ axis, thereby breaking the inversion symmetry. Consequently, the combined spectral weight of all left or right eigenmodes accumulates along an edge in the $y$ direction, reflecting these symmetry properties. Similarly, the NH term $i\tau_y h_y$ [see Eq.~\eqref{eq:NHfields}] breaks reflection symmetry about the $x$ axis and fourfold rotational symmetry about the $z$ axis, while preserving reflection symmetry about the $y$ axis, and hence breaking the inversion symmetry. Accordingly, the combined spectral weight of all left or right eigenmodes accumulates along an edge in the $x$ direction, consistent with the symmetry of the system. This directional NH skin effect is the conventional form, which we refer to here as the \emph{asymmetric NH skin effect} and which has been extensively studied in recent years. Finally, the NH term $i\tau_z h_z$ [see Eq.~\eqref{eq:NHfields}] breaks both the reflection symmetries while preserves fourfold rotational symmetry and inversion symmetry. In this case, the combined spectral weight of all left or right eigenmodes exhibits no directional bias but instead accumulates preferentially near the four corners. We refer to this phenomenon as the \emph{symmetric NH skin effect}. Therefore, presence (absence) of four-fold rotational and inversion symmetries decides the symmetric (asymmetric) NH skin effect, and in the presence of asymmetric NH skin effect, the reflection symmetries decide its directionality~\cite{Salib2026}.

To quantify the NH skin effect, we also compute the inverse participation ratio of each eigenstate (indexed by $n$), defined as
\begin{equation}
{\rm IPR}^{n}_{\rm L}= \sum_{j} \; \sum_{\tau=\pm} \big| \Psi^{n, \tau}_{\rm L} (j) \big|^2,
\end{equation}
where $\Psi^{n, \tau}_{\rm L} (j)$ denotes the amplitude of the left (L) eigenmode with eigenvalue $E_n$ (generically complex) on the $j$th site and orbital $\tau$. Since we exclusively focus on left eigenmodes throughout this work, from which the analogous results for right eigenmodes can be inferred, we use ${\rm IPR}^{n}_{\rm L} \equiv {\rm IPR}$ for notational simplicity. For all three orientations of the NH field, we identify the in-gap edge modes in the topological regime by their system-size-independent inverse participation ratio; these modes are absent in the trivial regime. Additionally, for the NH fields $h_x$ and $h_y$, we consistently identify a few modes with large, system-size-independent inverse participation ratio values, irrespective of the topology. These modes correspond to the skin modes. More remarkably, for the NH field $h_z$, we cannot distinguish individual skin modes by their large inverse participation ratio values, as the inverse participation ratio remains finite for all modes, irrespective of the underlying topology. This observation suggests that all modes contribute to the symmetric NH skin effect. We also note that the symmetric NH skin effect is considerably weaker than its asymmetric or conventional counterpart. Next, we examine the signatures of topology in the NH Qi-Wu-Zhang model in the presence of ordinary lattice defects, together with the emergence of asymmetric and symmetric NH skin effects around them. Since the results for the NH fields $h_x$ and $h_y$ are similar, hereafter we solely focus on $h_x$ and $h_z$.

\begin{figure*}
    \centering
    \includegraphics[width=1.\linewidth]{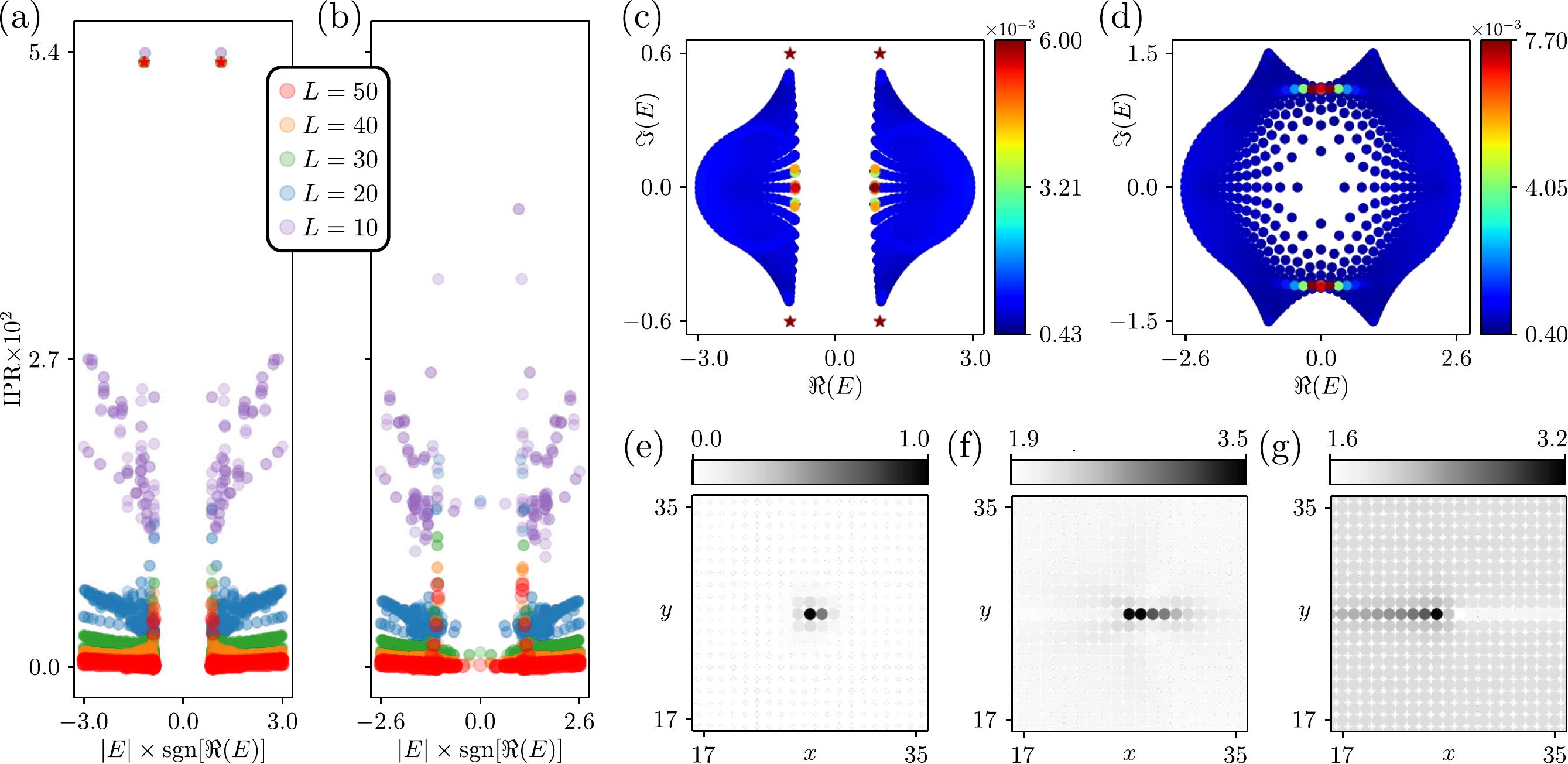}
    \caption{Inverse participation ratio (IPR), eigen spectrum (color-coded according to the IPR value), and local density of states for a square lattice with a single substitution defect at the center of the system. We take $m_0=-1.0$ so that the topologically nontrivial system is in the ${\rm M}$ phase, and set $t=t_0=1$. The non-Hermitian parameter $h^{\rm back}_{x}=0.5$ and $h_{x}^{\rm sub}=1.5$ [(a), (c), (e), and (f)], and $h^{\rm back}_{x}=1.5$ and $h_{x}^{\rm sub}=0.5$ [(b), (d), and (g)], respectively placing the system in topological and trivial regimes. The IPR of the left-eigenvectors for increasing system size $L=10a,20a,30a,40a,50a$ [(a) and (b)], where $a$ is the lattice spacing. In (a), the two highest-IPR states in the $L=50a$ lattice are identified with the `$\star$' symbol. Panels (c) and (d) show the complex eigen-spectrum of the $L=50a$ system, where eigenvalues are colored according to their IPR values, and in (c) the same two highest-IPR from (a) are marked with the `$\star$' symbol. (e) The joint local density of states for two eigenstates marked by the `$\star$' symbol, showing its \emph{asymmetric} distribution around the substitution site. Panels (f) and (g) show the local density of states of all left-eigenvectors, showing the \emph{asymmetric} non-Hermitian skin effect located near the defect sites, for $(h^{\rm back}_{x},h_{x}^{\rm sub})=(0.5,1.5)$ and $(h^{\rm back}_{x},h_{x}^{\rm sub})=(1.5,0.5)$, respectively. We arrive at qualitatively similar results for IPR and local density of states for the right eigenvectors. Throughout we impose periodic boundary conditions in both directions.
    }~\label{fig:substitution_ipr_x}
\end{figure*}

\section{Ordinary Lattice Defects: Bound states and non-Hermitian skin effects}~\label{sec:DefectsTheory}

Having established the necessary background, we are now ready to present our theoretical findings on topological bound states localized near the cores of ordinary lattice defects and the emergent NH skin effects around them, shown in Fig.~\ref{fig:background}(c). In what follows, we discuss these effects for vacancies [Sec.~\ref{subsec:vacancy}], Schottky pairs [Sec.~\ref{subsec:Schottky}], substitution defects [Sec.~\ref{subsec:substitution}], interstitials [Sec.~\ref{subsec:interstitial}], and Frenkel pairs [Sec.~\ref{subsec:Frenkel}]. Since the results for NH fields $h_x$ and $h_y$ are qualitatively similar (Fig.~\ref{fig:squarelatticeNH}), we restrict our analysis to two specific orientations of the NH field: $\vec{h}=(h_x,0,0)$ (denoted simply by $h_x$ hereafter) and $\vec{h}=(0,0,h_z)$ (denoted simply by $h_z$ hereafter). Throughout, we fix the parameters of the Hermitian part of the Qi-Wu-Zhang model at $m_0=-1$ and $t=t_0=1$, corresponding to the topological parameter regime, while varying the strength of the NH field $\vec{h}$ to access both topological (for $|\vec{h}|=0.5$) and trivial (for $|\vec{h}|=1.5$) phases; see Figs.~\ref{fig:background}(a) and~\ref{fig:background}(b). We separately tune only $h_x$, keeping $h_y=h_z=0$ and only $h_z$ while keeping $h_x=h_y=0$. Throughout, we impose periodic boundary conditions in both direction to remove any effects of the edge-localized modes. For simplicity, we exclusive focus on the left eigenmodes, from which the results with the right eigenmodes can be inferred, which we brief mention at the end of this section.

\begin{figure*}
    \centering
    \includegraphics[width=1.\linewidth]{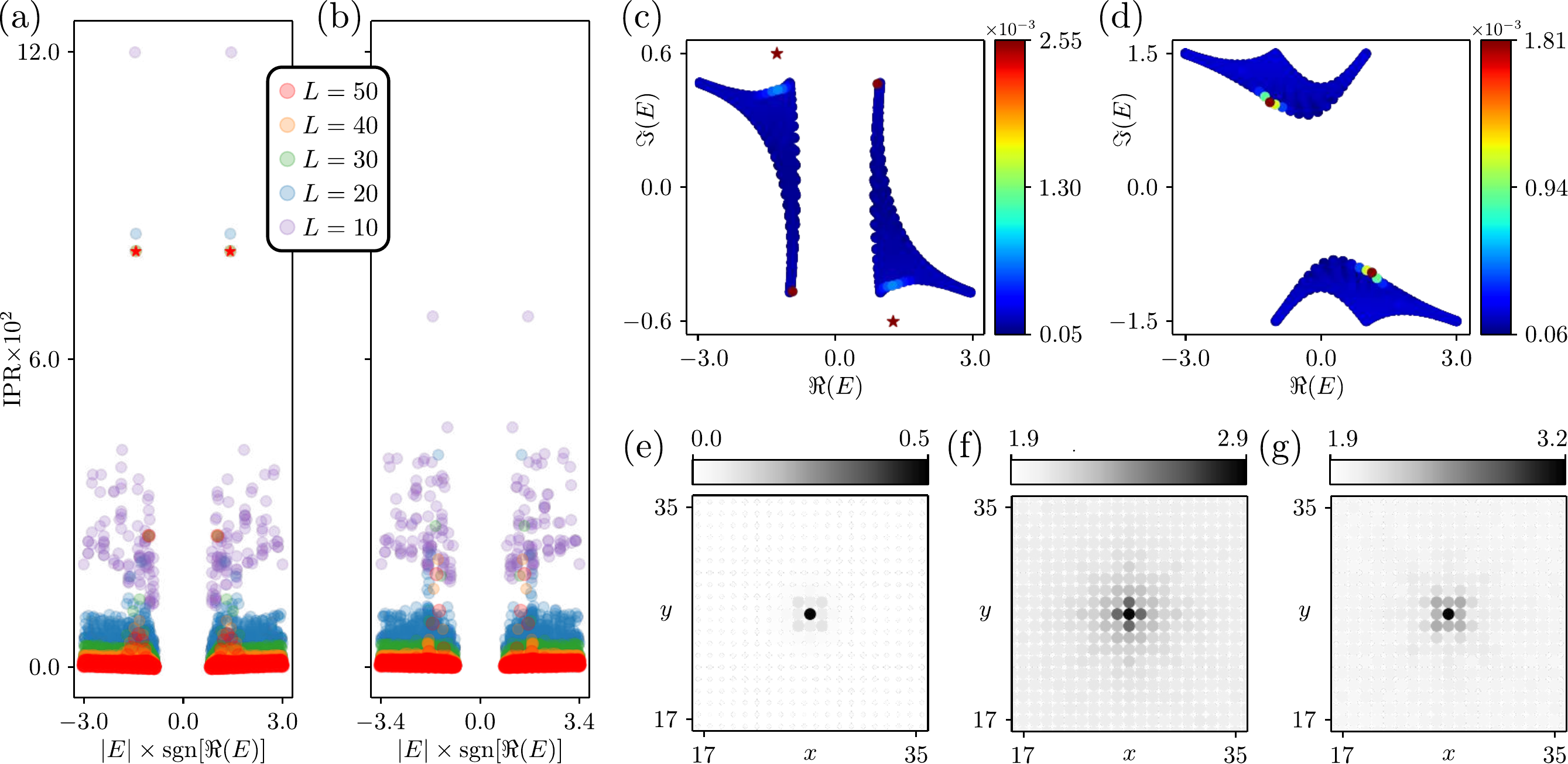}
    \caption{Inverse participation ratio (IPR), eigen spectrum (color-coded according to the IPR value), and local density of states for a square lattice with a single substitution defect at the center of the system. We take $m_0=-1.0$ so that the topologically nontrivial system is in the ${\rm M}$ phase, and set $t=t_0=1$. The non-Hermitian parameter $h^{\rm back}_{z}=0.5$ and $h_{z}^{\rm sub}=1.5$ [(a), (c), (e), and (f)], and $h^{\rm back}_{z}=1.5$ and $h_{z}^{\rm sub}=0.5$ [(b), (d), and (g)], respectively placing the system in topological and trivial regimes. The IPR of the left-eigenvectors for increasing system size $L=10a,20a,30a,40a,50a$ [(a) and (b)], where $a$ is the lattice spacing. In (a), the two highest-IPR states in the $L=50a$ lattice are identified with the `$\star$' symbol. Panels (c) and (d) show the complex eigen-spectrum of the $L=50a$ system, where eigenvalues are colored according to their IPR values, and in (c) the same two highest-IPR from (a) are marked with the `$\star$' symbol. (e) The joint local density of states for two eigenstates marked by the `$\star$' symbol, showing its \emph{symmetric} distribution around the substitution site. Panels (f) and (g) show the local density of states of all left-eigenvectors, showing the \emph{symmetric} non-Hermitian skin effect located near the defect sites, for $(h^{\rm back}_{z},h_{z}^{\rm sub})=(0.5,1.5)$ and $(h^{\rm back}_{z},h_{z}^{\rm sub})=(1.5,0.5)$, respectively. We arrive at qualitatively similar results for IPR and local density of states for the right eigenvectors. Throughout we impose periodic boundary conditions in both directions.
    }
    \label{fig:substitution_ipr_z}
\end{figure*} 

\subsection{Vacancy}~\label{subsec:vacancy}

We begin with the vacancy defect, which corresponds to the absence of a lattice site. We introduce a vacancy by removing both orbitals from a designated site, along with all hopping terms connecting it to the rest of the lattice. See Fig.~\ref{fig:background}(c). For convenience, we choose odd multiples of $a$ for the linear dimension $L$ along each direction and remove the central site, thereby preserving $C_4$ symmetry. However, none of our results depend on such a symmetry. Under periodic boundary conditions, the results are also insensitive to the choice of vacancy location.

For a weak NH field of magnitude $h_x=0.5$, two isolated in-gap energy states emerge, localized around the vacancy defect. The corresponding left eigenmodes exhibit a slight bias toward the $+x$ direction. These modes are topological in nature, as they disappear for a stronger NH field of magnitude $h_x=1.5$. For both weak and strong NH fields, the amplitudes of all left eigenmodes are sharply peaked around the vacancy, with an additional bias toward the $-x$ direction, consistent with an asymmetric NH skin effect around the defect and the crystallographic symmetry properties of such a NH field, discussed in Sec.~\ref{subsec:NHskinregularlattice}. These findings are further corroborated by the system-size dependence of the inverse participation ratio. The complete set of results is presented in Fig.~\ref{fig:vacancy_ipr_x}. All the outcomes remain valid for the NH field $h_y$, with the difference that the spectral weights of the defect-bound modes and the combined spectral weight of all modes exhibit a bias along the $y$ direction.

For a weak NH field $h_z$, we likewise observe two in-gap energy modes, which disappear for a stronger field, confirming their topological origin. However, the corresponding left eigenfunctions are uniformly distributed around the defect core. Meanwhile, the amplitudes of all left eigenmodes are strongly peaked near the vacancy in a symmetric fashion, irrespective of the strength of $h_z$, in agreement with its transformation properties under various discrete lattice symmetries (see Sec.~\ref{subsec:NHskinregularlattice}). This observation supports the emergence of a symmetric NH skin effect. These conclusions are further corroborated by the system-size dependence of the inverse participation ratio. The results are presented in Fig.~\ref{fig:vacancy_ipr_z}. The existence of vacancy-bound topological modes and the associated symmetric and asymmetric NH skin effects for both $h_x$ and $h_z$ can be understood from the fact that a vacancy effectively creates a small boundary within the lattice.

\begin{figure*}
    \centering
    \includegraphics[width=1.\linewidth]{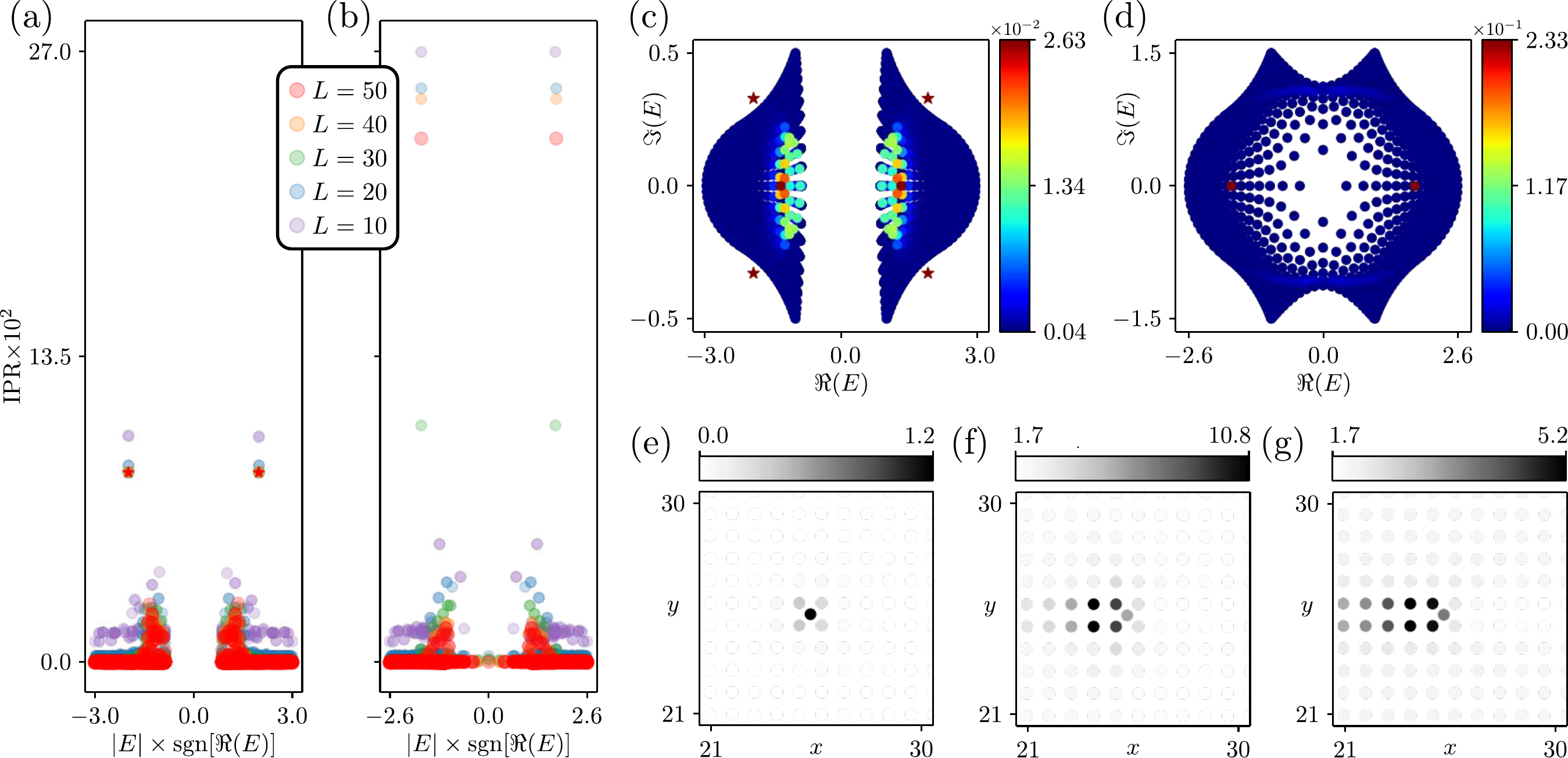}
    \caption{Inverse participation ratio (IPR), eigen spectrum (color-coded according to the IPR value), and local density of states for a square lattice with a single interstitial defect at the center of the system. We take $m_0=-1.0$ so that the topologically nontrivial system is in the ${\rm M}$ phase, and set $t=t_0=1$. The non-Hermitian parameter $h^{\rm back}_{x}=0.5$ and $h_{x}^{\rm int}=1.5$ [(a), (c), (e), and (f)], and $h^{\rm back}_{x}=1.5$ and $h_{x}^{\rm int}=0.5$ [(b), (d), and (g)], respectively placing the system in topological and trivial regimes. The IPR of the left-eigenvectors for increasing system size $L=10a,20a,30a,40a,50a$ [(a) and (b)], where $a$ is the lattice spacing. In (a), the two highest-IPR states in the $L=50a$ lattice are identified with the `$\star$' symbol. Panels (c) and (d) show the complex eigen-spectrum of the $L=50a$ system, where eigenvalues are colored according to their IPR values, and in (c) the same two highest-IPR from (a) are marked with the `$\star$' symbol. (e) The joint local density of states for two eigenstates marked by the `$\star$' symbol, showing its \emph{symmetric} distribution around the substitution site. Panels (f) and (g) show the local density of states of all left-eigenvectors, showing the \emph{asymmetric} non-Hermitian skin effect located near the defect sites, for $(h^{\rm back}_{x},h_{0x}^{\rm int})=(0.5,1.5)$ and $(h^{\rm back}_{x},h_{x}^{\rm int})=(1.5,0.5)$, respectively. We arrive at qualitatively similar results for IPR and local density of states for the right eigenvectors. Throughout we impose periodic boundary conditions in both directions.
    }
    \label{fig:interstitial_ipr_x}
\end{figure*}

\subsection{Schottky pair}~\label{subsec:Schottky}

In ionic solids, a Schottky pair consists of two vacancies, one involving a cation and the other an anion, thereby preserving global charge neutrality while allowing local charge imbalance. In our construction, we use orbital parity as an analog of ionic charge and define a Schottky pair defect by removing opposite-parity orbitals from two distinct lattice sites. See Fig.~\ref{fig:background}(c). To maintain independence between the $x$ and $y$ positions, we choose the two sites along the same lattice diagonal and parameterize their separation in units of $\sqrt{2}a$. Although this defect breaks $C_4$ symmetry, $C_2$ symmetry (tow-fold rotational symmetry around the $z$ axis) can be preserved by centering the pair along the diagonal. Accordingly, for even side lengths ($L$), the separation must be an odd multiple of $\sqrt{2}a$, whereas for odd side lengths, it must be an even multiple of $\sqrt{2}a$. Although our results are qualitatively insensitive to such lattice parameter choices.

For a weak NH field with strength $h_x=0.5$, two isolated in-gap states emerge, localized around the two well-separated cores of the Schottky defect. The corresponding left eigenmodes exhibit a slight bias toward the $+x$ direction, similar to that observed for a vacancy. These states, however, disappear at a stronger NH field of magnitude $h_x=1.5$, indicating their topological origin. For both weak and strong NH fields, the amplitudes of all left eigenmodes are sharply peaked around two cores of the defect, with an additional bias toward the $-x$ direction, consistent with the anticipated asymmetric NH skin effect around a Schottky pair. These findings are further supported by the system-size dependence of the inverse participation ratio. All the results are depicted in Fig.~\ref{fig:schottky_ipr_x}. These outcomes remain valid for the NH field $h_y$, with the difference that the spectral weights of the defect-bound modes and the combined spectral weight of all modes exhibit a bias along the $y$ direction.

\begin{figure*}
    \centering
    \includegraphics[width=1.\linewidth]{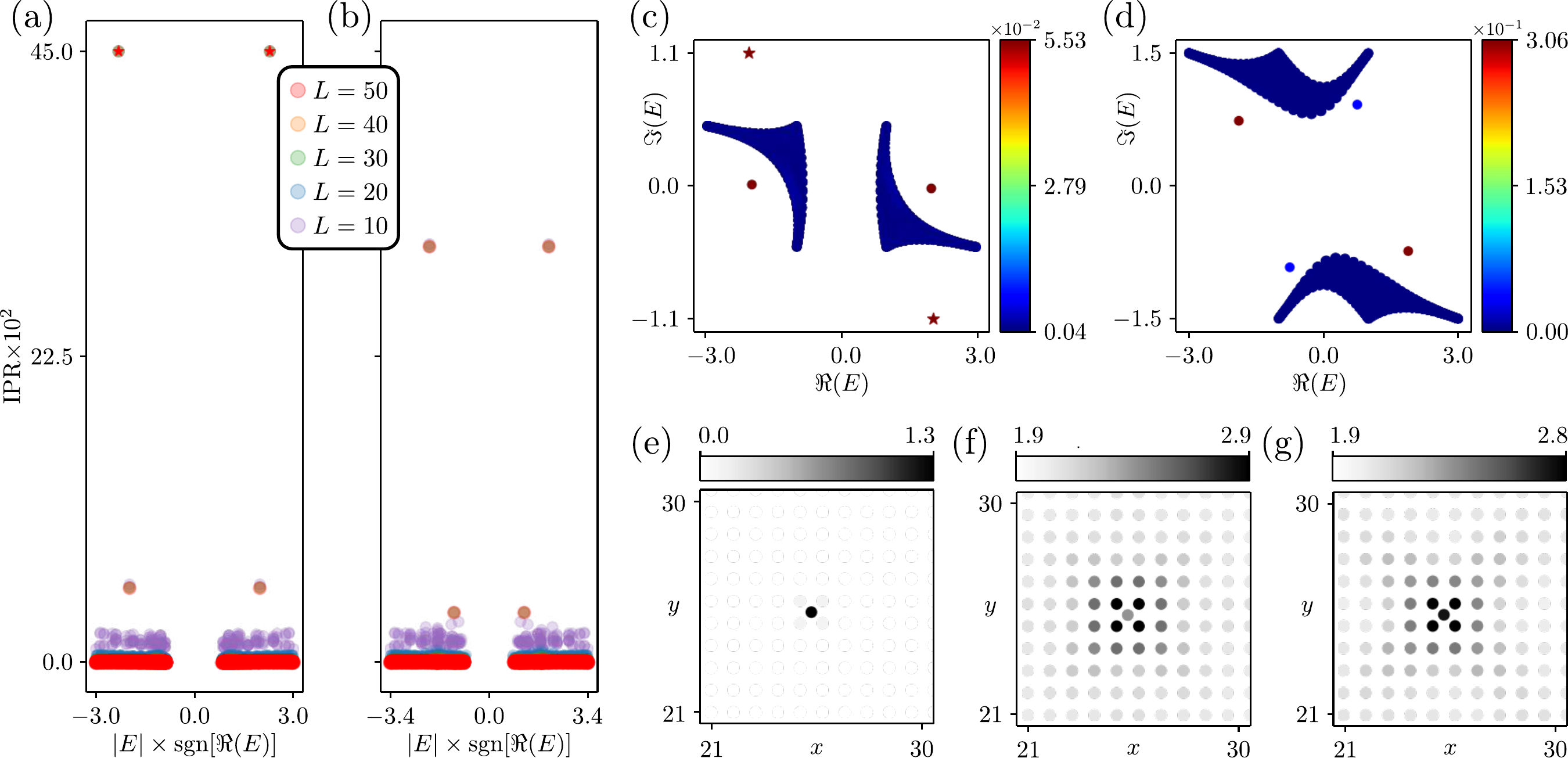}
    \caption{Inverse participation ratio (IPR), eigen spectrum (color-coded according to the IPR value), and local density of states for a square lattice with a single interstitial defect at the center of the system. We take $m_0=-1.0$ so that the topologically nontrivial system is in the ${\rm M}$ phase, and set $t=t_0=1$. The non-Hermitian parameter $h^{\rm back}_{z}=0.5$ and $h_{z}^{\rm int}=1.5$ [(a), (c), (e), and (f)], and $h^{\rm back}_{z}=1.5$ and $h_{z}^{\rm int}=0.5$ [(b), (d), and (g)], respectively placing the system in topological and trivial regimes. The IPR of the left-eigenvectors for increasing system size $L=10a, 20a, 30a, 40a, 50a$ [(a) and (b)], where $a$ is the lattice spacing. In (a), the two highest-IPR states in the $L=50a$ lattice are identified with the `$\star$' symbol. Panels (c) and (d) show the complex eigen-spectrum of the $L=50a$ system, where eigenvalues are colored according to their IPR values, and in (c) the same two highest-IPR from (a) are marked with the `$\star$' symbol. (e) The joint local density of states for two eigenstates marked by the `$\star$' symbol, showing its \emph{symmetric} distribution around the substitution site. Panels (f) and (g) show the local density of states of all left-eigenvectors, showing the \emph{symmetric} non-Hermitian skin effect located near the defect sites, for $(h^{\rm back}_{z},h_{z}^{\rm int})=(0.5,1.5)$ and $(h^{\rm back}_{z},h_{z}^{\rm int})=(1.5,0.5)$, respectively. We arrive at qualitatively similar results for IPR and local density of states for the right eigenvectors. Throughout we impose periodic boundary conditions in both directions.
    }
    \label{fig:interstitial_ipr_z}
\end{figure*} 

In the presence of a Schottky pair defect, even a weak NH field $h_z$ gives rise to two in-gap energy modes, which disappear at stronger fields, confirming their topological nature. The corresponding left eigenfunctions are uniformly distributed around the two defect cores. Meanwhile, the amplitudes of all left eigenmodes remain strongly peaked near the two well-separated cores in a symmetric fashion for both weak and strong $h_z$, consistent with the emergence of a symmetric NH skin effect. These observations are further anchored by the system-size dependence of the inverse participation ratio. The results are presented in Fig.~\ref{fig:schottky_ipr_z}. Spatial variation of such defect-bound modes and the NH skin effects (both symmetric and asymmetric) around the Schotky defect in the presence of NH fields $h_x$ and $h_z$ are compatible with their symmetry transformations under various discrete lattice symmetries of the Qi-Wu-Zhang model (see Sec.~\ref{subsec:NHskinregularlattice}) and their existence stems from the fact that Schottky pair acts like a half-boundary within the lattice. However, the half-boundary nature of the Schottky pair defect leaves its imprint on the symmetric NH skin effects, which despite showing a peak near both the associated lattice sites manifests a uniform background. Nonetheless, one such a uniform background is subtracted the symmetric NH skin effect shows prominent peaks only around two defect sites (not shown explicitly in Fig.~\ref{fig:schottky_ipr_z}).

\subsection{Substitution}~\label{subsec:substitution}

Real materials are often permeated by impurities, also known as substitution defects. Unlike vacancies or Schottky pair, substitution defects do not involve the removal (or addition) of new sites but rather the replacement of a typical atom by another. See Fig.~\ref{fig:background}(c). We mimic such defects in NH topological models as follows. The NH field strength at every site is $h^{\rm back}_{j}$ (say), except at the center site, which defines the substitution defect and where the field takes the value $h^{\rm sub}_{j}$ (say), with $j=x$ and $z$. We choose $h^{\rm back}_{j}$ and $h^{\rm sub}_{j}$ not only to be different but also to correspond to topologically distinct phases, shown in Figs.~\ref{fig:squarelatticeNH}(a) and~\ref{fig:squarelatticeNH}(b). Specifically, we consider two configurations: (a) weak $h^{\rm back}_{j}=0.5$ and strong $h^{\rm sub}_{j}=1.5$, corresponding to an overall topological phase, and (b) strong $h^{\rm back}_{j}=1.5$ and weak $h^{\rm sub}_{j}=0.5$, corresponding to an overall trivial phase.

\begin{figure*}
    \centering
    \includegraphics[width=1.\linewidth]{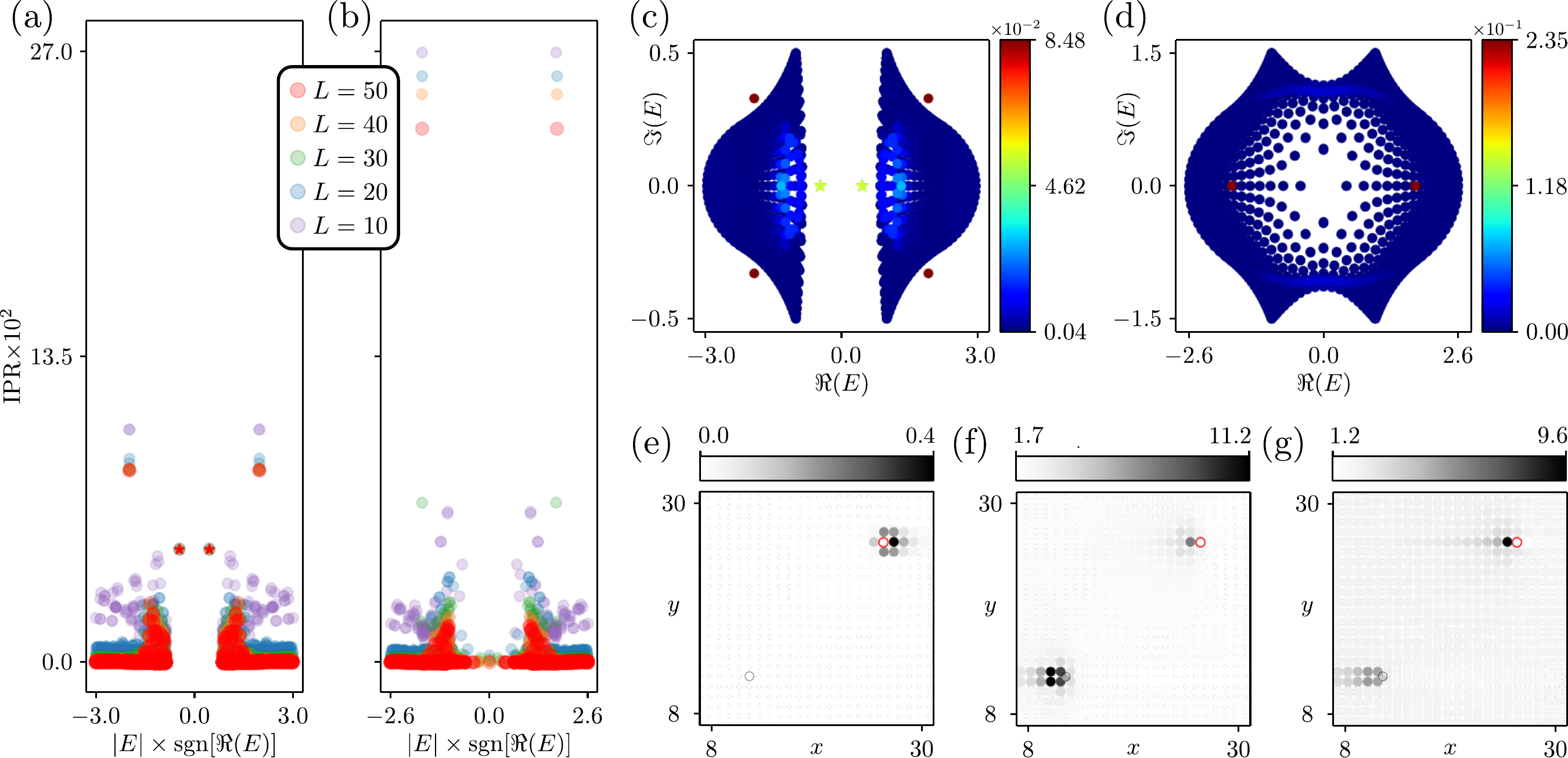}
    \caption{Inverse participation ratio (IPR), eigen spectrum (color-coded according to the IPR value), and local density of states for a square lattice with a single Frenkel pair defect. We take $m_0=-1.0$ so that the topologically nontrivial system is in the ${\rm M}$ phase, and set $t=t_0=1$. The non-Hermitian parameter $h^{\rm back}_{x}=0.5$ and $h_{x}^{\rm int}=1.5$ [(a), (c), (e), and (f)], and $h^{\rm back}_{x}=1.5$ and $h_{x}^{\rm int}=0.5$ [(b), (d), and (g)], respectively placing the system in topological and trivial regimes. The IPR of the left-eigenvectors for increasing system size $L=10a,20a,30a,40a,50a$ [(a) and (b)] with the corresponding separation between the defect pair being $3.5\sqrt2a, 5.5\sqrt2a, 7.5\sqrt2a, 11.5\sqrt2a, 13.5\sqrt2a$, respectively, where $a$ is the lattice spacing. In (a), the two highest-IPR states in the $L=50a$ lattice are identified with the `$\star$' symbol. Panels (c) and (d) show the complex eigen-spectrum of the $L=50a$ system, where eigenvalues are colored according to their IPR values, and in (c) the same two highest-IPR from (a) are marked with the `$\star$' symbol. (e) The joint local density of states for two eigenstates marked by the `$\star$' symbol, showing its \emph{symmetric} distribution around the substitution site. Panels (f) and (g) show the local density of states of all left-eigenvectors, showing the \emph{asymmetric} non-Hermitian skin effect located near the defect sites, for $(h^{\rm back}_{x},h_{x}^{\rm int})=(0.5,1.5)$ and $(h^{\rm back}_{x},h_{x}^{\rm int})=(1.5,0.5)$, respectively. We arrive at qualitatively similar results for IPR and local density of states for the right eigenvectors. Throughout we impose periodic boundary conditions in both directions. The red circle shows the vacancy site of the Frenkel pair defect. 
    }
    \label{fig:frenkel_pair_ipr_x}
\end{figure*}

For $j=x$ and NH field configuration (a), four isolated in-gap energy states emerge, localized around the substitution defect. Such modes are absent for NH field configuration (b), confirming their topological origin. The amplitudes of these topological modes are strongly peaked near the substitution defect, with a bias toward the $+x$ direction. The combined spectral weight of all left eigenmodes is likewise peaked around the defect, with its tail inclined toward the $+x$ and $-x$ directions for NH field configurations (a) and (b), respectively, supporting the emergence of an asymmetric NH skin effect near the lattice defect. These conclusions are further substantiated by the system-size dependence of the inverse participation ratio. All the above results are shown in Fig.~\ref{fig:substitution_ipr_x}. Such outcomes remain valid for the NH field with $j=y$, with the difference that the spectral weights of the defect-bound modes and the combined spectral weight of all modes exhibit a bias along the $y$ direction.

For $j=z$ and NH field configuration (a), two in-gap energy states emerge, symmetrically localized around the substitution defect, with an \emph{almost} system-size-independent inverse participation ratio. The absence of such modes for NH field configuration (b) confirms their topological origin. Even with the NH field oriented along the $z$ direction in parameter space, the combined spectral weight of all left eigenmodes remains strongly peaked near the substitution defect in a symmetric fashion, consistent with the symmetric NH skin effect discussed above. This behavior is further substantiated by the system-size dependence of the inverse participation ratio. The corresponding results are shown in Fig.~\ref{fig:substitution_ipr_z}. While the spatial profiles of substitution-bound topological modes and the associated NH skin effects in the presence of the NH fields $h_x$ and $h_z$ are consistent with their transformations under discrete lattice symmetries (see Sec.~\ref{subsec:NHskinregularlattice}), their existence stems from the fact that, in both configurations (a) and (b), the substitution defect locally alters the topological environment, thereby creating an effective boundary (rather than a naked boundary, as in the case of a vacancy or a Schottky pair).

\subsection{Interstitial}~\label{subsec:interstitial}

An interstitial defect arises when an extra atom occupies an interatomic space within a periodic crystal structure. We mimic this phenomenon by introducing an additional site at an irregular position at the center of the system (results are qualitatively insentive to such a choice of location), residing in between four neighboring regular lattice sites. See Fig.~\ref{fig:background}(c). As in the case of a substitution defect, we denote the on-site NH field at this defect by $h^{\rm int}_j$, while the NH field at all regular lattice sites is set to $h^{\rm back}_j$, where $j=x$ and $z$. We consider two configurations of $h^{\rm back}_j$ and $h^{\rm int}_j$, labeled (a) and (b) in Sec.~\ref{subsec:substitution}, with $h^{\rm sub}_j \to h^{\rm int}_j$ therein.

\begin{figure*}
    \centering
    \includegraphics[width=1.\linewidth]{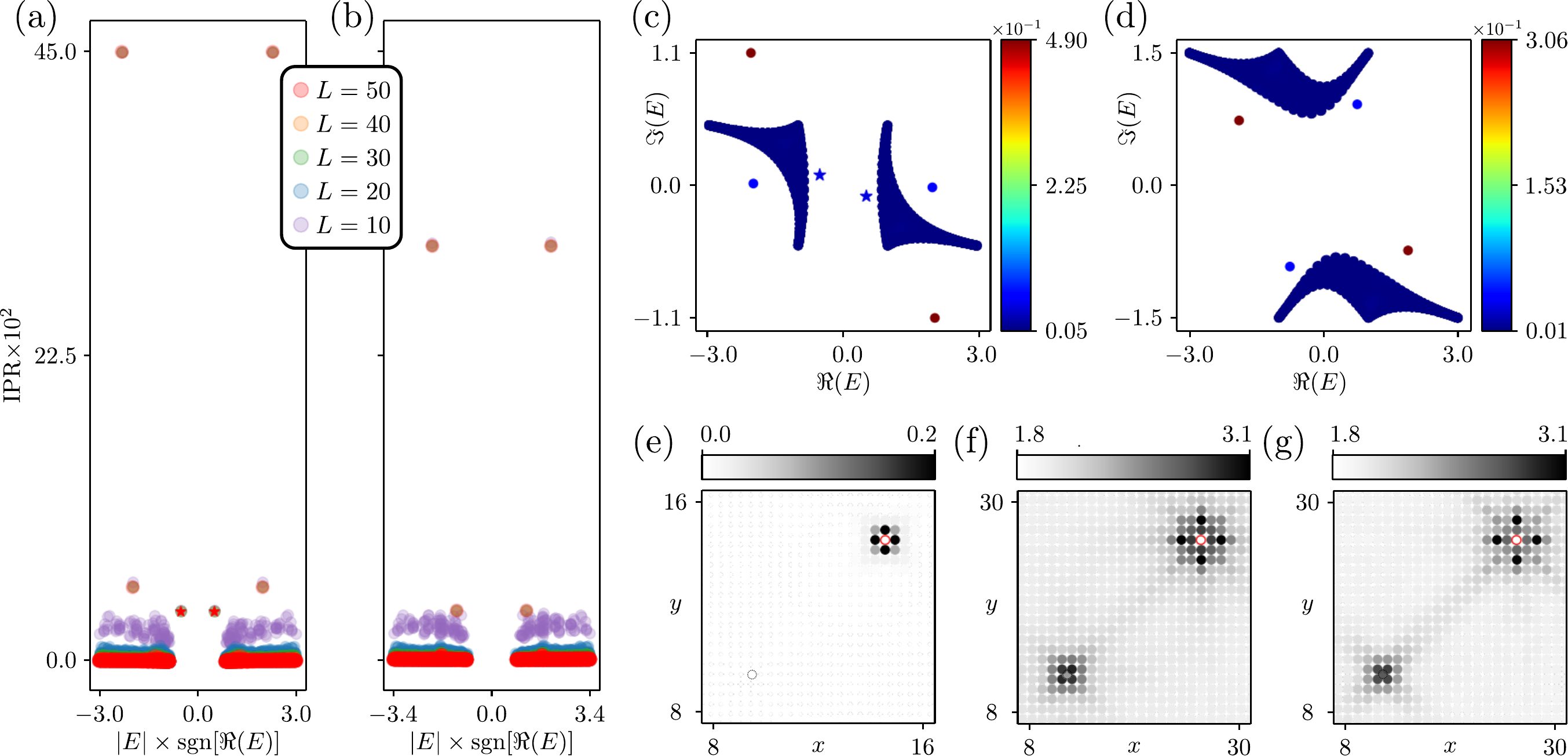}
    \caption{Inverse participation ratio (IPR), eigen spectrum (color-coded according to the IPR value), and local density of states for a square lattice with a single Frenkel pair defect. We take $m_0=-1.0$ so that the topologically nontrivial system is in the ${\rm M}$ phase, and set $t=t_0=1$. The non-Hermitian parameter $h^{\rm back}_{z}=0.5$ and $h_{z}^{\rm int}=1.5$ [(a), (c), (e), and (f)], and $h^{\rm back}_{z}=1.5$ and $h_{z}^{\rm int}=0.5$ [(b), (d), and (g)], respectively placing the system in topological and trivial regimes. The IPR of the left-eigenvectors for increasing system size $L=10a,20a,30a,40a,50a$ [(a) and (b)] with the corresponding separation between the defect pair being $3.5\sqrt2a, 5.5\sqrt2a, 7.5\sqrt2a, 11.5\sqrt2a, 13.5\sqrt2a$, respectively, where $a$ is the lattice spacing. In (a), the two highest-IPR states in the $L=50a$ lattice are identified with the `$\star$' symbol. Panels (c) and (d) show the complex eigen-spectrum of the $L=50a$ system, where eigenvalues are colored according to their IPR values, and in (c) the same two highest-IPR from (a) are marked with the `$\star$' symbol. (e) The joint local density of states for two eigenstates marked by the `$\star$' symbol, showing its \emph{symmetric} distribution around the substitution site. Panels (f) and (g) show the local density of states of all left-eigenvectors, showing the \emph{symmetric} non-Hermitian skin effect located near the defect sites, for $(h^{\rm back}_{z},h_{z}^{\rm int})=(0.5,1.5)$ and $(h^{\rm back}_{z},h_{z}^{\rm int})=(1.5,0.5)$, respectively. We arrive at qualitatively similar results for IPR and local density of states for the right eigenvectors. Throughout we impose periodic boundary conditions in both directions. The red circle shows the vacancy site of the Frenkel pair defect. 
    }
    \label{fig:frenkel_pair_ipr_z}  
\end{figure*}

For the NH field configuration (a) and $j=x$, four isolated in-gap energy states emerge, localized around the interstitial defect. These modes disappear for the NH field configuration (b), confirming their topological origin. Amplitudes of these topological modes are strongly peaked near the interstitial defect, with a weak bias toward the $-x$ direction. Similarly, the combined spectral weight of all left eigenmodes is peaked around the defect, with its tail inclined toward the $-x$ direction for both NH field configurations (a) and (b), consistent with an asymmetric NH skin effect near the interstitial lattice defect. These conclusions are further substantiated by the system-size dependence of the inverse participation ratio. All these results are displayed in Fig.~\ref{fig:interstitial_ipr_x}. The same behavior persists for an NH field with $j=y$, except that the spectral weights of both the defect-bound modes and all left eigenmodes exhibit a bias along the $y$ direction.

For $j=z$ and NH field configuration (a), two in-gap energy states emerge, symmetrically localized around the interstitial defect, with an \emph{almost} system-size-independent inverse participation ratio. The absence of such modes for NH field configuration (b) confirms their topological origin. Even with the NH field oriented along the $z$ direction in parameter space, the combined spectral weight of all left eigenmodes remains strongly peaked near the interstitial defect in a symmetric fashion for both configurations (a) and (b), consistent with the symmetric NH skin effect. This behavior is further supported by the system-size dependence of the inverse participation ratio. The corresponding results are shown in Fig.~\ref{fig:interstitial_ipr_z}. While the origin of interstitial-bound topological modes and the NH skin effect around it are qualitatively similar to the ones with a substitution, their distinct spatial orientations with $h_x$ and $h_z$ are accordance with their discrete lattice symmetries (see Sec.~\ref{subsec:NHskinregularlattice}).

\subsection{Frenkel pair}~\label{subsec:Frenkel}

Finally, we consider the Frenkel pair defect, which occurs in real materials when an atom or ion leaves its lattice site and occupies an interstitial site. A Frenkel pair can therefore be viewed as a combination of a vacancy and an interstitial defect. We adopt the same construction as for an isolated interstitial defect, but additionally introduce a single vacancy in the system. The NH field at all remaining regular lattice sites (after the vacancy is introduced) is denoted by $h^{\rm back}_j$, while that at the interstitial site is denoted by $h^{\rm int}_j$. The pair of NH field strengths $h^{\rm back}_j$ and $h^{\rm int}_j$ characterizes the Frenkel pair defect. We consider the two configurations (a) and (b) discussed previously for substitution and interstitial defects in Sec.~\ref{subsec:substitution} and Sec.~\ref{subsec:interstitial}, respectively.

For NH field configuration (a) and $j=x$, four isolated in-gap energy states emerge, localized around the vacancy component of the defect. Their topological origin is confirmed by the disappearance of these modes for NH field configuration (b). Interestingly, the amplitudes of these modes are strongly peaked near the vacancy component of the defect, with a weak bias toward the $-x$ direction, while no appreciable spectral weight is observed near the interstitial site. The combined spectral weight of all left eigenmodes, on the other hand, is more strongly peaked around the interstitial defect for NH field configuration (a), whereas it is more strongly peaked around the vacancy for configuration (b). In both cases, however, the tail of this spectral weight is inclined toward the $-x$ direction. Taken together, these observations are consistent with an asymmetric NH skin effect near the Frenkel pair defect and the discrete symmetry properties of the associated NH field. These conclusions are further substantiated by the system-size dependence of the inverse participation ratio. All these results are presented in Fig.~\ref{fig:frenkel_pair_ipr_x}. The same behavior persists for an NH field with $j=y$, except that the spectral weights of both the defect-bound modes and all left eigenmodes exhibit a bias along the $y$ direction.

For $j=z$ and NH field configuration (a), two in-gap energy states emerge, symmetrically localized somewhat exclusive around the vacancy of the Frenkel pair defect, with an \emph{almost} system-size-independent inverse participation ratio. The absence of such modes for NH field configuration (b) confirms their topological origin. Even with the NH field oriented along the $z$ direction in parameter space, the combined spectral weight of all left eigenmodes remains more strongly peaked around the interstitial site in a symmetric fashion for both configurations (a) and (b), consistent with the symmetric NH skin effect. This behavior is further substantiated by the system-size dependence of the inverse participation ratio. All the corresponding results are depicted in Fig.~\ref{fig:frenkel_pair_ipr_z}, manifesting discrete lattice symmetry of such a NH field. While both vacancy and interstitial of the Frenkel pair defect effectively create boundaries within the lattice, our findings demonstrate that vacancy is more effective at trapping localized topological modes by creating naked boundaries, whereas interstitial favors wavefunction accumulation (NH skin effect) due to the local congestion of sites around it.

\subsection{Concluding remarks}

Next, we proceed to experimentally demonstrate these theoretical observations using NH acoustic lattices. As a final remark in this section, we note that all results obtained with the NH field $h_z$ remain completely unchanged when considering the right eigenvectors instead. By contrast, the results for the NH field $h_x$ obtained from the right eigenvectors remain qualitatively similar to those discussed above for the left eigenvectors, with one crucial difference: the tails of the spectral weights associated with both the isolated defect-bound modes and the combined contribution from all modes extend in opposite directions for the right and left eigenvectors. Recall that we here report all the results by setting $m_0=-1$, yielding an ${\rm M}$ phase in the original Qi-Wu-Zhang model. We arrive at qualitatively similar results with $m_0=+1$ corresponding to the $\Gamma$ phase of such a model. Given these close similarities of all such results with the one we explicitly present here (Figs.~\ref{fig:vacancy_ipr_x}-\ref{fig:frenkel_pair_ipr_z}), we do not them explicitly here for brevity.

\begin{figure*}[t!]
    \centering
   \includegraphics[width=\linewidth]{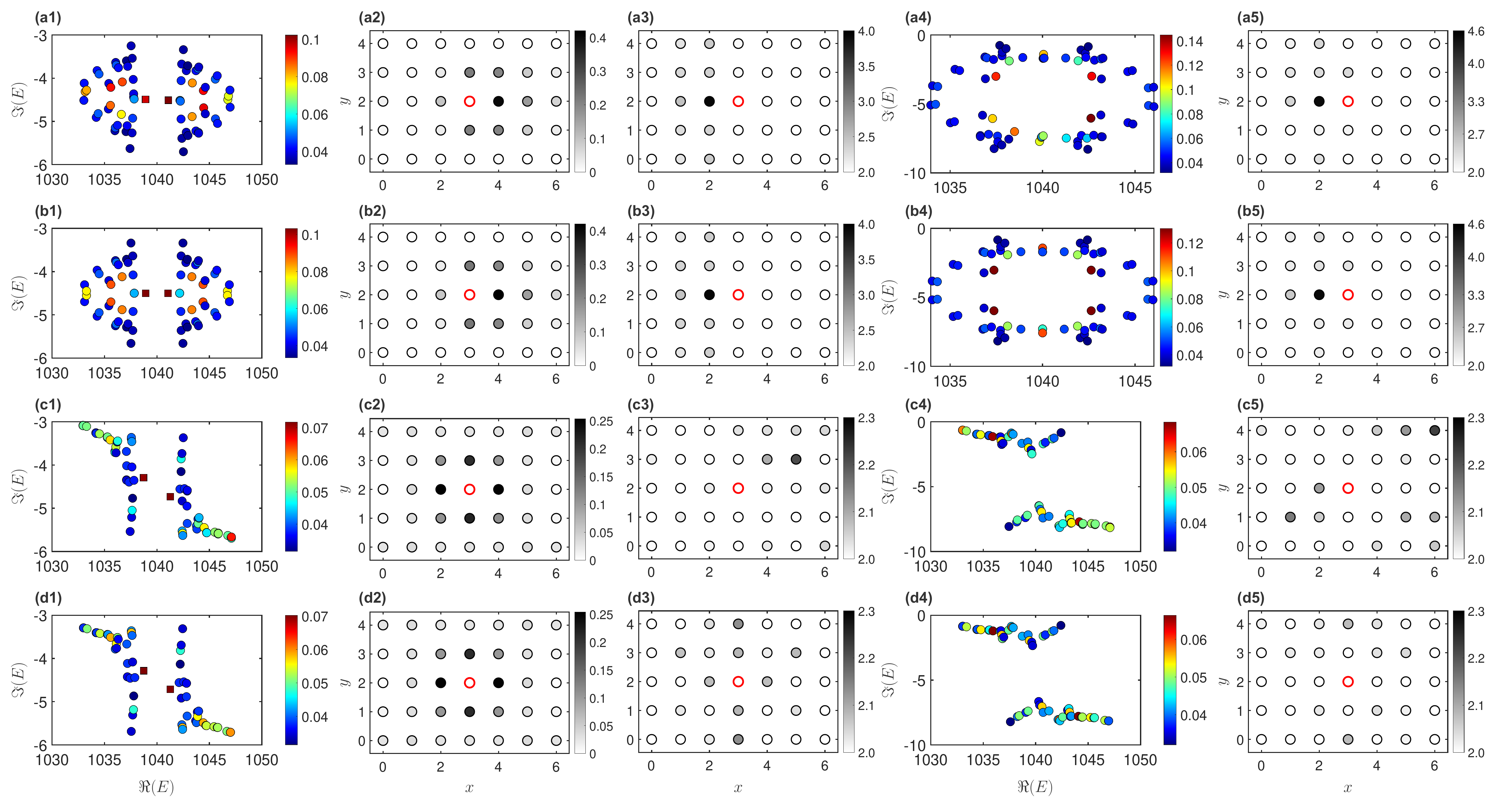}
    \caption{Measured and calculated spectra and left-mode densities for a vacancy in a $5 \times 7$ non-Hermitian (NH) acoustic lattice with periodic boundary conditions. Rows (a) and (c) show the experimental results, and rows (b) and (d) show the corresponding tight-binding simulations. The NH field is along $x$, denoted by $h_x$, in (a) and (b) and is along $z$, denoted by $h_z$, in (c) and (d). The first, second, and third columns show the results for weak NH field of strength $0.5$, and the fourth and fifth columns show the results for strong NH field of strength $1.5$. The first and fourth columns display the complex frequencies in Hz, color-coded by the left-mode site inverse participation ratio. Squares in the first column identify the selected pair, whose summed density appears in the second column. The third and fifth columns give the summed density of all left modes. In the spatial panels (second, third, and fifth columns), $x$ and $y$ are in units of the lattice spacing. The red circle marks the vacancy.}
    \label{fig:exp_vacancy}
\end{figure*}

\section{Experimental observations}~\label{sec:acoustic}

Having theoretically established topologically robust localized modes near ordinary pointlike lattice defects, along with the emergence of conventional (asymmetric) and unconventional (symmetric) NH skin effects with different NH fields, we next describe how to test these predictions in programmable NH acoustic lattices with its setup being shown schematically in Fig.~\ref{fig:exp_setup}. In the following two subsections, we first describe the experimental setup [Sec.~\ref{subsec:Expsetup}] and then present the results [Sec.~\ref{subsec:Expresults}].

\subsection{Experimental setup}~\label{subsec:Expsetup}

We program a coupled acoustic cavity system~\cite{Zhang2021AcousticNHSE, Cheng2023RevealingTopology, Chen2024RobustTemporalAdiabatic, Zhong2025HigherOrderSkinEffect, Zhong2025SpectralTransition, Zhang2026HiddenMultistability, Liu2026HigherDimensionalPointGap, Wu2026DislocationNHSE, Yuan2026ErraticNHSE, Mains2026OrdinaryDefectsTopology, Zhong2026DislocationBoundStates, Zhong2026NonBlochSupercells, Zhong2026ErraticNHLocalization, Zhao2026NonBlochExceptionalPoints} according to the real-space Hamiltonian in Eq.~\eqref{eq:angleTB}. As shown in Fig.~\ref{fig:exp_setup}(a), two acoustic cavities at each lattice site represent the two orbitals of opposite parities, denoted by $+$ and $-$. The complex pressure amplitude of the dipolar mode in each cavity plays the role of the corresponding orbital amplitude. A controller adjusts the gain and phase of the signal picked up by a microphone before feeding it to a loudspeaker~\cite{Mains2026OrdinaryDefectsTopology, Zhong2026DislocationBoundStates, Zhong2026NonBlochSupercells, Zhong2026ErraticNHLocalization, Zhao2026NonBlochExceptionalPoints}. Feeding the signal back to the same cavity tunes its complex resonance frequency, while directing {the signal} to a different cavity implements a hopping between the two orbitals. The target acoustic Hamiltonian is
\begin{equation}~\label{eq:acoustic_mapping}
    H_{\rm ac}=(f_0-i\gamma_0) {\vec I} +s\mathcal{H}_{\rm gen},
\end{equation}
where $f_0=1040\,\mathrm{Hz}$ is the reference frequency, $\gamma_0=4.5\,\mathrm{Hz}$ is the common damping rate, $s=2.5\,\mathrm{Hz}$ sets the frequency scale, and ${\vec I}$ is an identity matrix. The overall shift and rescaling leave the eigenvectors of $\mathcal{H}_{\rm gen}$ unchanged. Here $\mathcal{H}_{\rm gen}$ denotes the generic Hamiltonian in the presence of a lattice defect [see Eq.~\eqref{eq:angleTB}]. Throughout the experiments, we set $t=t_0=1$ and $m_0=-1$.

\begin{figure*}[t!]
    \centering
    \includegraphics[width=\linewidth]{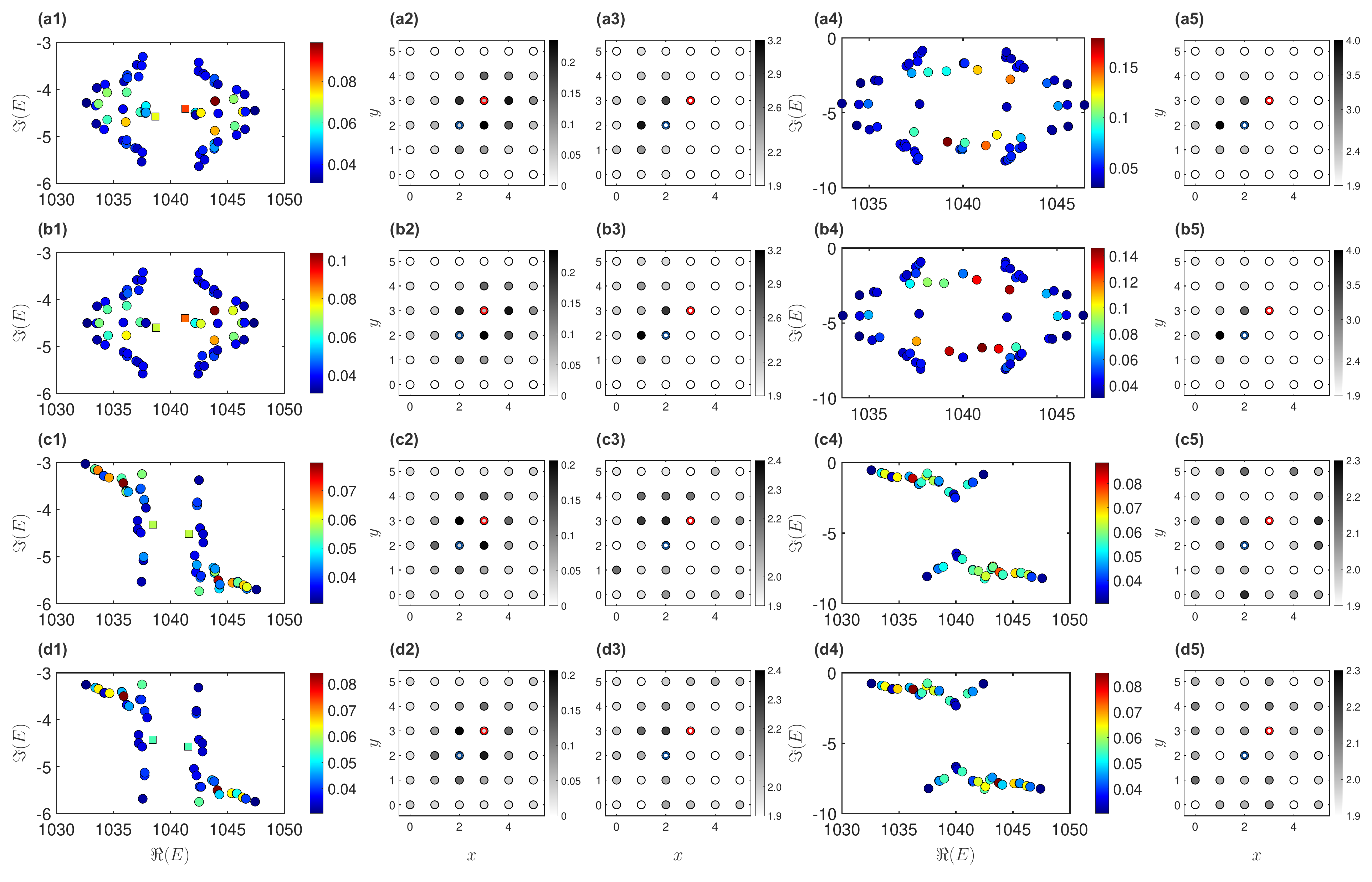}
    \caption{Measured and calculated spectra and left-mode densities for a Schottky pair in a $6\times6$ non-Hermitian (NH) acoustic lattice with periodic boundary conditions. Rows (a) and (c) show the experimental results, and rows (b) and (d) show the corresponding tight-binding simulations. The NH field is along $x$, denoted by $h_x$, in (a) and (b) and is along $z$, denoted by $h_z$, in (c) and (d). The first, second, and third columns show the results for weak NH field of strength $0.5$, and the fourth and fifth columns show the results for strong NH field of strength $1.5$. The first and fourth columns display the complex frequencies in Hz, color-coded by the left-mode site inverse participation ratio. Squares in the first column identify the selected pair, whose summed density appears in the second column. The third and fifth columns give the summed density of all left modes. In the spatial panels (second, third, and fifth columns), $x$ and $y$ are in units of the lattice spacing. The red and blue circles marks the orbital-selective half-vacancies, together constituting the Schottky pair defect.
    }
    \label{fig:exp_schottky}
\end{figure*}

We implement the two NH fields $h_x$ and $h_z$ separately, as illustrated in Fig.~\ref{fig:exp_setup}(b). The on-site frequencies of the two orbitals {in the presence of the NH field $h_z$} are tuned through self-feedback to
\begin{equation}
    f_{\pm}=f_0\pm s m_0-i\bigl(\gamma_0\mp s h_z\bigr).
\end{equation}
Thus, for $h_z>0$, the damping rate of the $+$ orbital decreases by $s h_z$, while that of the $-$ orbital increases by the same amount. The real parts of the two frequencies remain unchanged.

To realize $h_x$, we feed the microphone signal from the $+$ cavity to the loudspeaker in the $-$ cavity of the same unit cell [Fig.~\ref{fig:exp_setup}(a)] and implement the reverse process through a second feedback channel. We tune these two channels independently to yield the same purely imaginary hopping amplitude, $\kappa_{+-}=\kappa_{-+}=i s h_x$. The resulting contribution to $H_{\rm ac}$ is therefore $i s h_x\tau_x$ [see Eq.~\eqref{eq:NHfields}]. For $h_x=0.5$ and $1.5$, the target hopping amplitudes in either directions are $1.25i\,\mathrm{Hz}$ and $3.75i\,\mathrm{Hz}$, respectively. Independent feedback channels between unit cells implement the hopping matrices shown in Eq.~\eqref{eq:angleTB}, including the angle-dependent hopping amplitudes to an interstitial site. We impose periodic boundary conditions by coupling the opposite edges of the lattice along both directions.

We calibrate the on-site frequencies and hopping amplitudes prior to activating the full lattice~\cite{Mains2026OrdinaryDefectsTopology, Zhong2026DislocationBoundStates}. With all inter-cavity couplings switched off, we fit the frequency response of each cavity to determine its complex resonance frequency and adjust the self-feedback accordingly. To calibrate the hopping from cavity $k$ to cavity $j$, we switch on only this coupling and drive cavity $k$ at a real frequency $f$. The calibrated complex pressures $p_j$ and $p_k$ on sites $j$ and $k$ respectively then satisfy $(f-f_j)p_j=\kappa_{jk}p_k$, where $f_j$ is the on-site frequency of the receiving cavity. Fitting the ratio $p_j/p_k$ as a function of $f$ yields the magnitude and phase of $\kappa_{jk}$, which we use to adjust the corresponding feedback channel.

We program the vacancy, substitution, and Frenkel pair on $5 \times 7$ lattices, and the Schottky pair and interstitial on $6\times6$ lattices. A vacancy removes both orbitals at the central site, while a Schottky pair removes one orbital from each of two diagonally adjacent sites, with the two removed orbitals having opposite parities. For a substitution, we change only the strength of the NH field at one site, leaving all intercell hoppings unchanged. Figure~\ref{fig:exp_setup}(c) illustrates this construction for $h_j^{\rm back}=0.5$ and $h_j^{\rm sub}=1.5$, with $j=x$ or $z$. An interstitial introduces an additional two-orbital site with hopping amplitudes determined by Eq.~\eqref{eq:angleTB} for $r_0=a$ and $R=1.1a$. A Frenkel pair combines a vacancy with an interstitial displaced by $\vec{r}_{\rm dis}=(-1.5a,-1.5a)$ from the vacancy.

For each type of defect and each orientation of the NH field, we consider background field strengths of $0.5$ and $1.5$, corresponding to the topological and trivial regimes, respectively, for $m_0=-1$ and $t=t_0=1$ [Figs.~\ref{fig:background}(a) and~\ref{fig:background}(b)]. At a substituted or interstitial site, we retain the same $m_0$ and field orientation as in the background, but set the field strength to $1.5$ and $0.5$, respectively.

\begin{figure*}[t!]
    \centering
    \includegraphics[width=\linewidth]{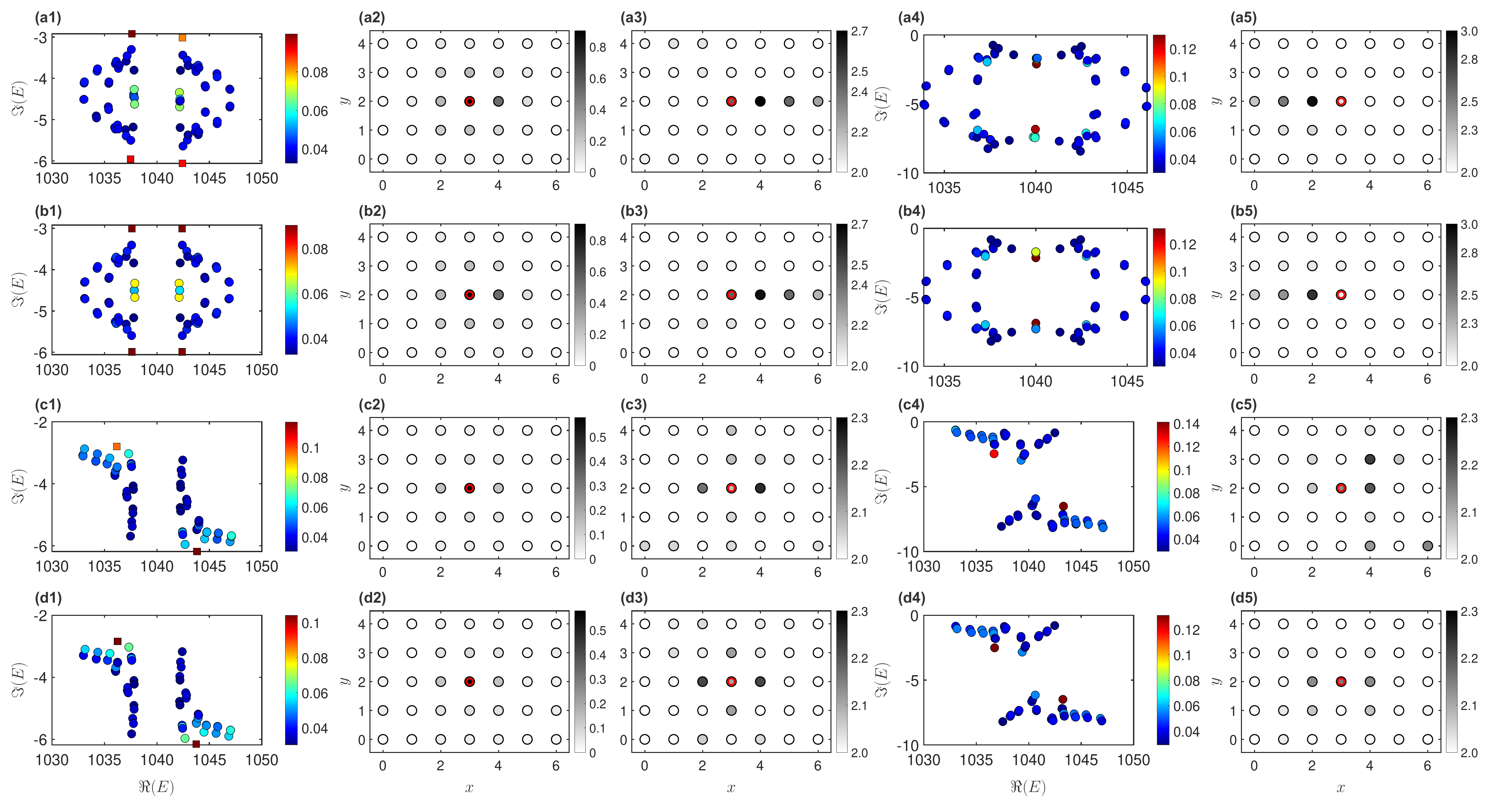}
    \caption{Measured and calculated spectra and left-mode densities for a single substitution in a $5 \times 7$ non-Hermitian (NH) acoustic lattice with periodic boundary conditions. Rows (a) and (c) show the experimental results, and rows (b) and (d) show the corresponding tight-binding simulations. The NH field is along $x$, denoted by $h^{\rm back}_{x}$ and $h^{\rm sub}_{x}$, in (a) and (b) and is along $z$, denoted by $h^{\rm back}_{z}$ and $h^{\rm sub}_{z}$, in (c) and (d). The first, second, and third columns show the results for the NH fields $h^{\rm back}_{j}=0.5$ and $h^{\rm sub}_{j}=1.5$ with $j=x,z$, and the fourth and fifth columns show the results for strong NH fields $h^{\rm back}_{j}=1.5$ and $h^{\rm sub}_{j}=0.5$ with $j=x,z$. The first and fourth columns display the complex frequencies in Hz, color-coded by the left-mode site inverse participation ratio. Squares in the first column identify the selected pair, whose summed density appears in the second column. The third and fifth columns give the summed density of all left modes. In the spatial panels (second, third, and fifth columns), $x$ and $y$ are in units of the lattice spacing. The red circle marks the cell or site with a modified NH field (substitution site) with respect to its background strength. 
    }
    \label{fig:exp_substitution}
\end{figure*}

Having programmed the desired lattice, we excite one orbital at a time and record the amplitude and phase of the pressure in every cavity as we sweep the drive frequency $f$ around $f_0$. For a drive of complex amplitude $u_k(f)$ at orbital $k$, the response at orbital $j$ gives the matrix element $G_{jk}(f)=p_j(f)/u_k(f)$. Thus, a single choice of the driven orbital yields one column of the Green's matrix $G(f)$ [Fig.~\ref{fig:exp_setup}(d)]. Repeating the measurement for all $2\times5 \times 7=70$ orbitals of the lattice in Fig.~\ref{fig:exp_setup}(c), for example, yields the full $70\times70$ matrix at each frequency. Here the factor of 2 in a $5 \times 7$ lattice stems from two orbitals at each site.

For a frequency-independent acoustic Hamiltonian, $G(f)=(f\vec I-{\color{blue}H_{\rm ac}})^{-1}$, where $H_{\rm ac}$ is the realized acoustic Hamiltonian [see Eq.~\eqref{eq:acoustic_mapping}]. Consequently, a left eigenvector $\bra{\psi_n^L}$ of $H_{\rm ac}$ with complex eigenfrequency $E_n$ satisfies
\begin{equation}
    \bra{\psi_n^L}G(f)=\frac{\bra{\psi_n^L}}{f-E_n}.
\end{equation}
The Green's matrix and the acoustic Hamiltonian therefore share the same left eigenvectors. We track the eigenvalue branches of $G(f)$ as a function of $f$ and fit their magnitudes to $\lvert A_n/(f-E_n)\rvert$, where $A_n$ is a mode-dependent amplitude scale. For each fitted $E_n$, we use the corresponding left eigenvector of $G(f)$ at a drive frequency close to $\operatorname{Re}E_n$ to obtain the spatial profile of the mode. We compare these results with those obtained by directly diagonalizing $H_{\rm ac}$ in Eq.~\eqref{eq:acoustic_mapping} for the same lattice geometry and nominal parameters. With the experimental setup and the data analysis procedure described above, we now proceed to discuss the results.

\begin{figure*}[t!]
    \centering
    \includegraphics[width=\linewidth]{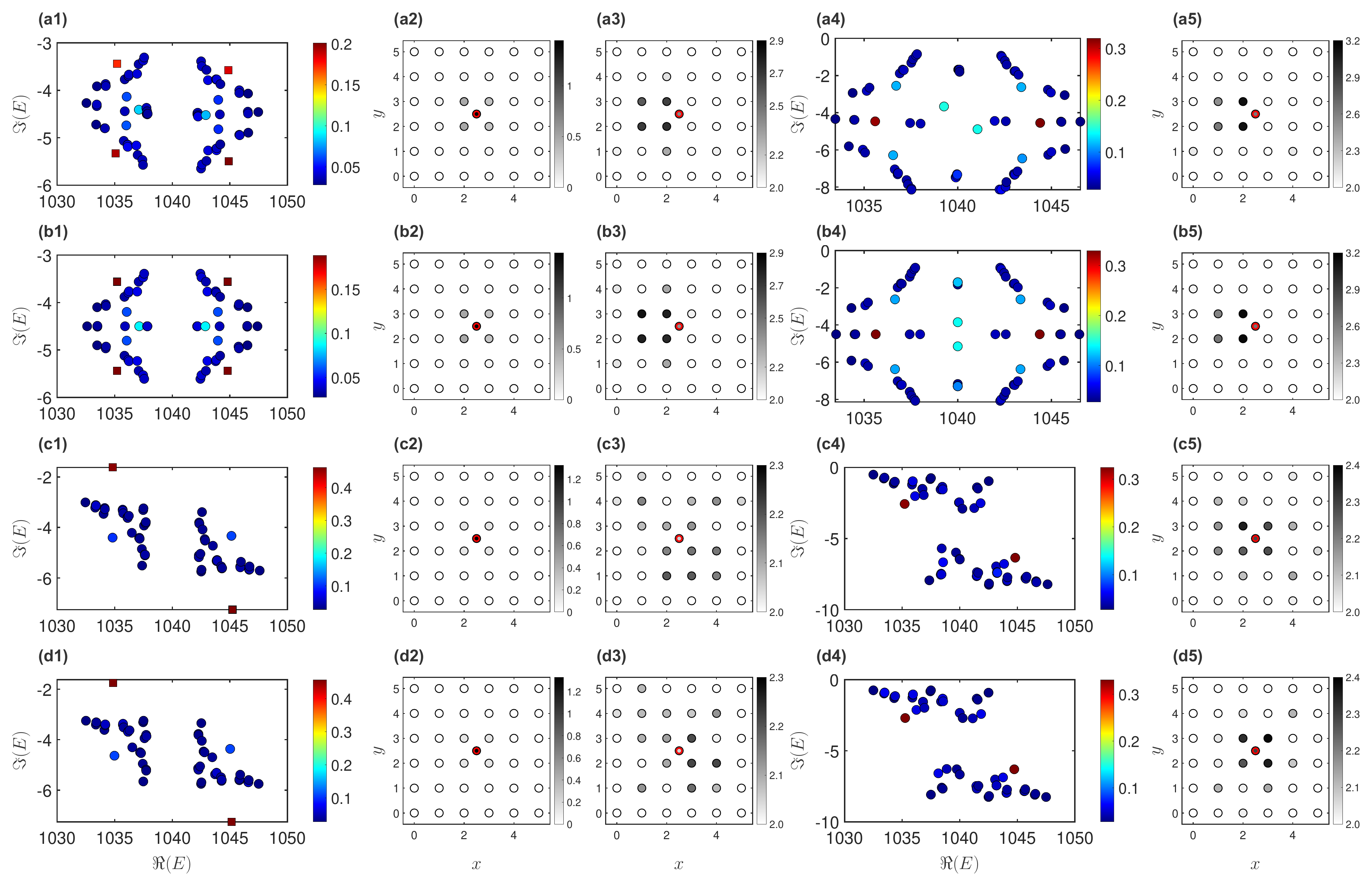}
    \caption{Measured and calculated spectra and left-mode densities for a single interstitial defect (red circle), introduced at the center of the system in between four regular lattice sites, in a $6\times6$ non-Hermitian (NH) acoustic lattice with periodic boundary conditions. Rows (a) and (c) show the experimental results. Rows (b) and (d) show the corresponding tight-binding simulations. The NH field is along $x$, denoted by $h^{\rm back}_{x}$ and $h^{\rm int}_{x}$, in (a) and (b) and is along $z$, denoted by $h^{\rm back}_{z}$ and $h^{\rm int}_{z}$, in (c) and (d). The first, second, and third columns show the results for the NH fields $h^{\rm back}_{j}=0.5$ and $h^{\rm int}_{j}=1.5$ with $j=x,z$, and the fourth and fifth columns show the results for strong NH fields $h^{\rm back}_{j}=1.5$ and $h^{\rm int}_{j}=0.5$ with $j=x,z$. The first and fourth columns display the complex frequencies in Hz, color-coded by the left-mode site inverse participation ratio. Squares in the first column identify the selected pair, whose summed density appears in the second column. The third and fifth columns give the summed density of all left modes. In the spatial panels (second, third, and fifth columns), $x$ and $y$ are in units of the lattice spacing. The NH field strength on the interstitial site is $h^{\rm int}_{j}$, while its strength on all the regular lattice sites is $h_{j}$.  
    }
    \label{fig:exp_interstitial}
\end{figure*}

\subsection{Results and discussion}~\label{subsec:Expresults}

\begin{figure*}[t!]
    \centering
    \includegraphics[width=\linewidth]{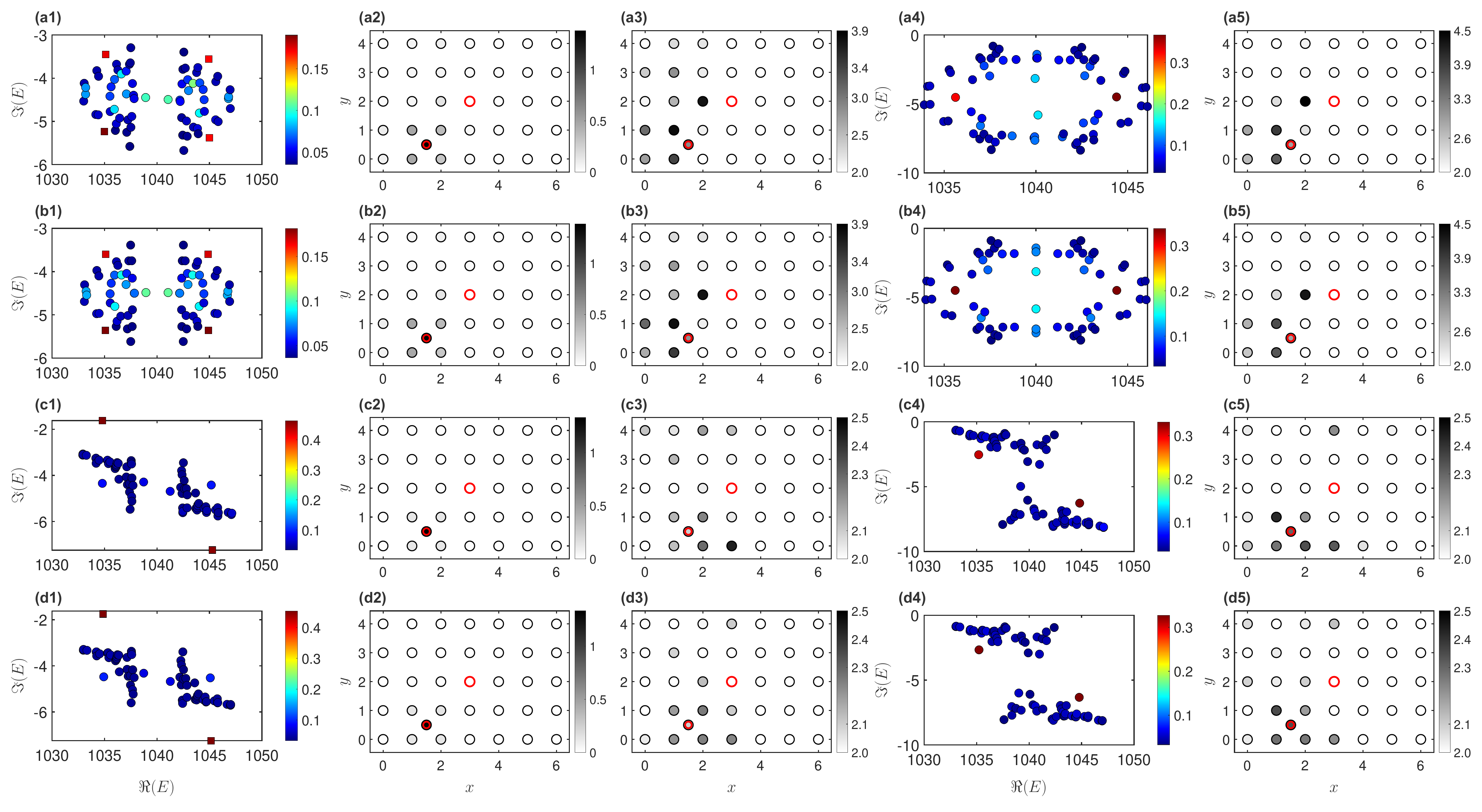}
    \caption{Measured and calculated spectra and left-mode densities for a Frenkel pair defect, composed of a vacancy (introduced at the center of the system and shown by the red circle) and an interstitial (placed in between four regular lattice sites and also shown by the red circle), in a $5 \times 7$ non-Hermitian (NH) acoustic lattice with periodic boundary conditions. Rows (a) and (c) show the experimental results, and rows (b) and (d) show the corresponding tight-binding simulations. The NH field is along $x$, denoted by $h^{\rm back}_{x}$ and $h^{\rm int}_{x}$, in (a) and (b) and is along $z$, denoted by $h^{\rm back}_{z}$ and $h^{\rm int}_{z}$, in (c) and (d). The first, second, and third columns show the results for the NH fields $h^{\rm back}_{j}=0.5$ and $h^{\rm int}_{j}=1.5$ with $j=x,z$, and the fourth and fifth columns show the results for strong NH fields $h^{\rm back}_{j}=1.5$ and $h^{\rm int}_{j}=0.5$ with $j=x,z$. The first and fourth columns display the complex frequencies in Hz, color-coded by the left-mode site inverse participation ratio. Squares in the first column identify the selected pair, whose summed density appears in the second column. The third and fifth columns give the summed density of all left modes. In the spatial panels (second, third, and fifth columns), $x$ and $y$ are in units of the lattice spacing. The NH field strength on the interstitial site is $h^{\rm int}_{j}$, while its strength on all the regular lattice sites is $h^{\rm back}_{j}$, where $j=x,z$.
    }
    \label{fig:exp_frenkel}
\end{figure*}

Figures~\ref{fig:exp_vacancy}-\ref{fig:exp_frenkel} compare the measured spectra and left-mode profiles with the tight-binding predictions. For a Euclidean-normalized left eigenvector $\bra{\psi_n^L}$, we define its intensity at lattice site $j$ as 
\begin{equation}
p_{nj}=\sum_{\sigma=\pm}|\psi^L_{n,j\sigma}|^2,
\end{equation}
with zero weight assigned to removed orbitals, where the summation is over two orbitals (denoted by $\sigma=\pm$). The spectral color scale gives the inverse participation ratio (IPR) of each state (labeled by $n$)
\begin{equation}
{\rm IPR}_n=\sum_j p_{nj}^2. 
\end{equation}
The second column shows the summed site intensity of the modes marked by squares in the first column. For the vacancy and the Schottky pair, we select the two modes whose calculated eigenfrequencies lie closest to $f_0-i\gamma_0$. For the substitution, interstitial, and Frenkel pair, we select the four modes with the highest calculated site inverse participation ratios for $h_x^{\rm back}=0.5$ and the two with the highest site inverse participation ratios for $h_z^{\rm back}=0.5$. We match the selected modes to the reconstructed resonances one to one in the complex-frequency plane. The third and fifth columns show the all-mode density $\rho_j=\sum_n p_{nj}$, which includes the selected modes.

(a) \emph{Vacancy}.~For the vacancy at weak NH fields, two resonances lie between the main groups of spectral points and their summed intensity is concentrated around the missing cell. At $h_x=0.5$, the summed intensity of the selected pair peaks at the nearest neighbor on the $+x$ side of the vacancy, whereas the all-mode density peaks at the nearest neighbor on the $-x$ side [see Figs.~\ref{fig:exp_vacancy}(a2,b2) and~\ref{fig:exp_vacancy}(a3,b3)]. The latter peak persists at $h_x=1.5$ [see Fig.~\ref{fig:exp_vacancy}(a5,b5)], even though the central pair is no longer spectrally isolated. This directional accumulation is qualitatively consistent with the asymmetric NH skin effect in Fig.~\ref{fig:vacancy_ipr_x}. At $h_z=0.5$, the selected pair has a more balanced profile around the vacancy. At both values of $h_z$, the all-mode density varies only weakly across the finite lattice, making the symmetric accumulation predicted in Fig.~\ref{fig:vacancy_ipr_z} difficult to resolve.

(b) \emph{Schottky pair}.~At weak fields, two central resonances carry appreciable weight near both half-vacancies. At $h_x=0.5$, their summed intensity is largest at the two sites immediately to the right of the half-vacancies [see Fig.~\ref{fig:exp_schottky}(a2,b2)]. The two largest values of the all-mode density occur immediately to the left of the half-vacancies at both $h_x=0.5$ and $1.5$ [see Fig.~\ref{fig:exp_schottky}(a3,b3) and~\ref{fig:exp_schottky}(a5,b5)]. The opposite spatial biases of the selected pair and the full spectrum at weak $h_x$ agree with Fig.~\ref{fig:schottky_ipr_x}. For $h_z$, the all-mode density shows weaker spatial variations with no comparable directional bias. The cores are only $\sqrt{2}a$ apart in this $6\times6$ lattice, whereas the profiles in Fig.~\ref{fig:schottky_ipr_z} are for well-separated cores.

(c) \emph{Substitution}.~For $(h_j^{\rm back},h_j^{\rm sub})=(0.5,1.5)$, corresponding to the toplogical regime, the selected-mode density peaks at the substituted site for both $j=x$ and $z$. See the second column of Fig.~\ref{fig:exp_substitution}. For $j=x$, the maximum of the all-mode density lies one lattice spacing to the $+x$ side of the substituted site [panels (a3,b3)]. Interchanging the two field strengths places the system in the trivial phase and shifts the maximum to the nearest neighbor on the $-x$ side, see Fig.~\ref{fig:exp_substitution}(a5,b5), in agreement with Fig.~\ref{fig:substitution_ipr_x}. For $j=z$, the all-mode density shows weaker variations around the substitution and no comparable directional bias (compare with Fig.~\ref{fig:substitution_ipr_z}).

(d) \emph{Interstitial}.~At $(h_j^{\rm back},h_j^{\rm int})=(0.5,1.5)$, the selected-mode density peaks at the interstitial site of the $6\times6$ lattice for both field orientations. See second column of Fig.~\ref{fig:exp_interstitial}. For $j=z$, the two selected resonances lie above and below the rest of the spectrum in the imaginary frequency [Fig.~\ref{fig:exp_interstitial}(c1,d1)]. For $j=x$, the all-mode density is enhanced on the $-x$ side of the interstitial site for both $(h_x^{\rm back},h_x^{\rm int})=(0.5,1.5)$ and $(1.5,0.5)$, showing qualitative similarities with Fig.~\ref{fig:interstitial_ipr_x}. For $j=z$, the enhancement is weaker and more evenly distributed around the interstitial, particularly at the higher background field (compare with Fig.~\ref{fig:interstitial_ipr_z}).

(e) \emph{Frenkel pair}.~For $(h_j^{\rm back},h_j^{\rm int})=(0.5,1.5)$, the selected modes with high inverse participation ratio value in the $5 \times 7$ lattice have their largest combined intensity at the interstitial site of the Frenkel pair defect for both field orientations as shown in the second column of Fig.~\ref{fig:exp_frenkel}. These modes lie away from the spectral center. The starred in-gap modes in Figs.~\ref{fig:frenkel_pair_ipr_x}(e) and~\ref{fig:frenkel_pair_ipr_z}(e) lie near the spectral center and concentrate around the vacancy. For $j=x$, the all-mode density is enhanced near both defects. At the lower background field, the peaks near the interstitial and immediately to the left of the vacancy are nearly equal [Fig.~\ref{fig:exp_frenkel}(a3,b3)]. At the higher background field, the peak to the left of the vacancy dominates [Fig.~\ref{fig:exp_frenkel}(a5,b5)]. For $j=z$, the all-mode density shows weaker spatial variations with no appreciable one-sided bias.

Across all five defect geometries, the Green's-matrix reconstructions reproduce the main spectral features and the locations of the selected-mode maxima obtained by direct diagonalization of the same finite lattices. The all-mode maps give the clearest evidence of directional skin accumulation for $h_x$. The corresponding contrast for $h_z$ is weaker in these finite lattices, even when individual modes are localized around the defect. The system-size dependence of the inverse participation ratio discussed above provides a separate test of localization for the defect modes.

\section{Summary and discussions}~\label{sec:finalsummary}

In summary, we have demonstrated that ordinary crystalline defects, despite their geometrically trivial nature, can engender a rich variety of localization phenomena in NH systems. In particular, such defects can act as localization centers for both topological bound states and NH skin accumulation, with the latter exhibiting either directional (asymmetric) or nondirectional (symmetric) spatial profiles, depending on the symmetry of the NH field. Our combined theoretical and experimental investigation establishes that defect-induced localization is a distinctive feature of NH systems, extending the phenomenology of the NH skin effect beyond conventional boundaries of regular or defect-free lattices, inner boundaries of fractals~\cite{Manna2023}, and topological lattice defects~\cite{Sun2021, Schindler2021, Bhargava2021, Panigrahi2022} and interfaces to intrinsic imperfections of a crystal. The experimental realization in programmable NH acoustic lattices further establishes the feasibility of observing and controlling these phenomena in at least engineered classical metamaterials. Building on a recent study that established ordinary lattice defects as probes of topology in Hermitian systems~\cite{Mains2026OrdinaryDefectsTopology}, the present work extends their role to NH topological systems. This opens an avenue for future investigations into the use of such defects to probe emergent topology in driven or Floquet topological phases, where defect-bound localized modes (normal or anomalous or mixed) may emerge near the center and/or boundaries of the Floquet Brillouin zone, as observed with dislocation~\cite{Nag2021, Salib2025} and disclination~\cite{Qin2024, Sabour2026} lattice defects.

Our findings open several promising directions for future investigations. An immediate avenue is to explore the interplay between multiple defects, their spatial arrangements, and disorder, which may give rise to collective localization phenomena and different forms of NH spectral accumulation. It would also be interesting to extend these investigations to interacting quantum systems and explore their manifestations in ultracold atomic gases, where controlled dissipation~\cite{Diehl2008, Yi2012, Harrington2022}, synthetic gauge fields~\cite{Aidelsburger2013, Aidelsburger2018}, and engineered nonreciprocal couplings offer promising routes to realizing NH dynamics in the presence of lattice defects. In this context, the cold-atomic setup are promising on which NH skin effects have recently been observed experimentally~\cite{Yan2022}.

On the classical front, photonic and coupled-resonator arrays~\cite{Weidemann2020}, topolectrical circuits~\cite{Helbig2020}, and mechanical metamaterials~\cite{Brandenbourger2019, Ghatak2020O} provide versatile platforms for investigating defect-bound modes and both asymmetric and symmetric NH skin effects. These possibilities suggest that ordinary lattice imperfections may serve not merely as unavoidable perturbations, but as tunable building blocks for designing and probing NH localization phenomena across a broad range of quantum and classical systems.

\acknowledgments

A.J.M.\ and B.R.\ were supported by NSF CAREER Grant No.~DMR-2238679 of B.R. 

\section*{Author contributions}

A.J.M.\ performed all the theoretical calculations. J.Z.\ carried out all the experiments under the supervision of Y.J. B.R.\ conceptualized and supervised the project, and played the lead role in drafting the manuscript. 

\section*{Conflicts of interest}

Authors declare no conflict of interest.

\bibliography{bib_NHDefect}

\end{document}